\documentclass[11pt,a4paper]{article}
\usepackage[margin=24mm]{geometry}
\usepackage{amsmath,amssymb,amsfonts,booktabs,graphicx}
\usepackage[numbers,sort&compress]{natbib}
\usepackage[colorlinks=true,linkcolor=blue,citecolor=blue,urlcolor=blue]{hyperref}
\usepackage{orcidlink}
\hypersetup{pdfauthor={Mohammad Reza Alipour},pdftitle={Linear mode stability of charged Gauss--Bonnet--AdS black holes along the triple line}}
\newcommand{\T}{\mathcal T}
\newcommand{\A}{\Ac}
\newcommand{\tht}{\vartheta}

\newcommand{\dd}{\mathrm{d}}
\newcommand{\Tc}{\mathcal{T}}
\newcommand{\Ac}{\mathcal{A}_{\rm s}}
\newcommand{\Ds}{\mathsf{D}}
\numberwithin{equation}{section}
\allowdisplaybreaks
\title{\textbf{Linear mode stability of charged Gauss--Bonnet--AdS black holes along the triple line}}
\author{Mohammad Reza Alipour\,\orcidlink{0000-0001-8074-7865}\thanks{E-mail: \href{mailto:mohamad.alipour.1994@gmail.com}{mohamad.alipour.1994@gmail.com}; \href{mailto:mr.alipour@stu.umz.ac.ir}{mr.alipour@stu.umz.ac.ir}}\\[0.8em]
\parbox{0.94\textwidth}{\centering\small
School of Physics, Damghan University, P.~O.~Box 3671641167, Damghan, Iran\\[0.3em]
Department of Physics, Faculty of Basic Sciences, University of Mazandaran, P.~O.~Box~\mbox{47416-95447}, Babolsar, Iran\\[0.3em]
Center for Theoretical Physics, Khazar University, 41 Mehseti Street, Baku, AZ1096, Azerbaijan}}
\date{}
\makeatletter
\renewcommand{\@fnsymbol}[1]{\ensuremath{\ast}}
\makeatother
\begin{document}
\maketitle
\begin{abstract}
Thermodynamic coexistence does not guarantee the dynamical stability of the coexisting phases. We investigate this distinction along the canonical triple line of charged black holes in six-dimensional Einstein--Gauss--Bonnet--AdS gravity. At fixed total charge and boundary sources, we find that the intermediate and large black holes are free of exponentially growing gravito-electromagnetic modes throughout the triple line. The small black hole develops a tensor instability below a unique dimensionless charge $q_*\simeq 0.07275204$ and remains mode stable at and above this threshold. Away from the triple line, we exhibit two degenerate global minima of the spherical free energy that are both tensor unstable. We establish scalar stability on all three branches through a common energy deformation and exact rational verification of two polynomial inequalities. As $q$ approaches $q_*$ from below, the critical multipole diverges as $(q_*-q)^{-1}$. For a class of nonextremal Lovelock black holes, we derive the limiting sequence $2m+1$ of rescaled tensor instability thresholds and its first correction, where $m$ labels the radial level. In six dimensions, the corresponding static pole residues in the formal boundary response are exponentially suppressed at fixed $m$ as $J=\ell(\ell+3)\to\infty$, with a $J^{5/2}$ prefactor. The instability occurs outside the regime of a controlled higher-derivative expansion.
\end{abstract}
\vspace{0.5em}
\clearpage
\tableofcontents
\clearpage

\section{Introduction}
The phase structure of asymptotically AdS black holes is determined by comparing the thermodynamic potentials of stationary solutions subject to the same boundary conditions. Higher-curvature interactions introduce additional length scales and can enrich this structure. In six-dimensional Einstein--Gauss--Bonnet gravity \cite{boulware,wiltshire}, the interplay between electric charge, the AdS radius and the Gauss--Bonnet coupling allows small, intermediate and large spherical black holes to coexist. Wei and Liu identified this triple coexistence in extended phase space \cite{wei2014}, while Frassino \textit{et al.} examined it within the broader context of Lovelock thermodynamics \cite{frassino}. Subsequent studies investigated the thermodynamic critical-point topology in different phase-space formulations \cite{sadeghi2024} and classified thermodynamic critical defects using the Brouwer degree \cite{hazarika2026}. Other work addressed transitions on the radial free-energy landscape \cite{wei2021,ma2025} and dynamical probes of the phases \cite{zhangprobe,lyapunov,cadoni}. The supercritical structure has also been explored through Lee--Yang theory, revealing two Widom lines separating three supercritical regions \cite{li2026}.

Equality of free energies, however, does not establish the stability of the corresponding geometries under spacetime perturbations. This distinction is particularly important in Lovelock gravity, where the characteristic structure of the perturbation equations depends on the background curvature. Tensor instabilities have been identified in certain families of small Gauss--Bonnet black holes \cite{dotti1,dotti2,gleiser,beroiz,konoplya2008,takahashisoda}. The master equations governing charged Lovelock black holes were derived by Takahashi \cite{takahashi2011,takahashi2012}. Konoplya and Zhidenko investigated eikonal instabilities, the associated quasinormal modes and their implications for holography \cite{konoplya,portrait,qnms}. Reall, Tanahashi and Way demonstrated that the loss of hyperbolicity can occur in the exterior of small Lovelock black holes \cite{reall}. Related investigations include gravitational quasinormal modes of neutral Gauss--Bonnet--AdS black holes \cite{mali2018}, spectral studies of perturbations of neutral asymptotically flat Gauss--Bonnet black holes \cite{baticdutykh2026}, and the comparison between boundary causality and hyperbolicity for five-dimensional spherical Gauss--Bonnet black holes \cite{ack}.

The question addressed here is whether all three thermodynamically coexisting black holes are free of exponentially growing gravito-electromagnetic perturbations. We establish a mode-stability classification along the canonical triple line by considering the tensor, vector and scalar sectors. An exact horizon criterion identifies a unique tensor-instability boundary on the small-black-hole branch. The vector sector is controlled by the known positivity argument \cite{takahashi2012}, while the coupled scalar sector is treated through a common deformation of the perturbation energy and exact polynomial sign certification. Together, these results determine the portion of the triple line on which all three geometries are mode stable. We also examine the intersection of the tensor-instability boundary with the thermodynamic critical line and two-phase coexistence.

Beyond this classification, we investigate how successive tensor modes become unstable near a simple horizon zero of the tensor characteristic coefficient. Under explicit assumptions on the background, the near-horizon problem reduces to a Morse-type spectral problem. This reduction determines the limiting sequence of rescaled radial thresholds and their first corrections for a class of Lovelock black holes. The resulting asymptotic law explains the divergence of the critical multipole near the stability boundary of the six-dimensional triple line.

Finally, we examine the coupling of these near-horizon modes to boundary tensor sources. Matching the horizon and asymptotic solutions determines the exponential suppression of the static pole residues and its leading algebraic prefactor. The unstable geometries satisfy the vacuum energy-flux positivity bounds \cite{collider,lovelockholo,buchel,bucheletal}, illustrating that such bounds alone do not ensure the stability of individual black-hole states. Moreover, finite higher-curvature couplings are subject to additional causality constraints in a consistent ultraviolet completion \cite{cemz}. Our boundary analysis therefore concerns the formal response of the classical radial problem at fixed harmonic. It does not establish the existence of a consistent unitary dual or the well-posedness of the full initial-value problem. Sections~\ref{sec:triple}--\ref{sec:surface} develop the coexistence criterion and the tensor onset law; section~\ref{sec:full} establishes the remaining mode-stability results, and section~\ref{sec:holo} treats the boundary response.

\section{Canonical triple coexistence}
\label{sec:triple}
We use the Einstein branch, a positive metric Gauss--Bonnet coupling $\alpha=(d-3)(d-4)\alpha_{\mathrm{GB}}$ for $d=6$, and a spherical horizon. The action is
\begin{equation}
I=\frac{1}{16\pi G_6}\int\dd^6x\sqrt{-g}
\left[R-2\Lambda+\frac{\alpha}{6}(R_{\mu\nu\rho\sigma}^2-4R_{\mu\nu}^2+R^2)-F_{\mu\nu}F^{\mu\nu}\right]+I_{\rm bdy},
\end{equation}
with $\Lambda=-10/L^2$. The boundary action includes the gravitational Dirichlet terms and the Maxwell charge Legendre transform restricted to the constant spherical harmonic, $I_{\rm Leg}^{(0)}=\int\dd\tau\,\bar A_\tau\mathcal Q$, where $\bar A_\tau$ is the spherical average of the boundary temporal potential. This equals the usual Maxwell Legendre boundary term on homogeneous saddles; the non-monopole gauge-field sources are held fixed in the perturbation problem (section~\ref{sec:bc}). In physical coordinates the electric field is $F_{\tau_{\rm phys}r_{\rm phys}}=Q/r_{\rm phys}^4$ (up to orientation); the conserved flux charge is $\mathcal Q=\Omega_4 Q/(4\pi G_6)$. The physical mass/enthalpy, entropy and Hawking temperature are
\begin{equation}
M=\frac{\Omega_4\alpha^{3/2}}{4\pi G_6}m,\quad
S_{\rm W}=\frac{\Omega_4\alpha^2}{4G_6}(h^4+4h^2),\quad
T_H=\frac{f'(h)}{4\pi\sqrt\alpha},
\end{equation}
where $\Omega_4=8\pi^2/3$ and $h,m,f'$ on the right are dimensionless. We use $r=r_{\rm phys}/\sqrt\alpha$, $\tau=\tau_{\rm phys}/\sqrt\alpha$ and $\dd s_{\rm phys}^2=\alpha\,\dd s^2$, and for the comparison with the thermodynamic literature we set $G_6=1$ and $P=-\Lambda/(8\pi)$. At fixed $P,Q,\alpha$ the thermodynamic potential is $M-TS_{\rm W}$, with $T$ the bath temperature, equal to $T_H$ on shell. It equals $\Omega_4\alpha^{3/2}F/(4\pi G_6)$; $M$ is enthalpy in the extended ensemble. For the dimensionless variables of Ref.~\cite{frassino}, set
\begin{equation}
 p=4\alpha P,\quad t=4\sqrt{\alpha}T,\quad
 q=\frac{Q}{\sqrt{2\pi}\,\alpha^{3/2}},
 \qquad g=\frac{\pi p}{5},\quad e=\frac{\pi q^2}{3}.
\end{equation}
Here $Q$ is the charge convention of Ref.~\cite{wei2021}; in particular $e=Q^2/(6\alpha^3)$. The relation $t=4\sqrt\alpha T_H=f'(h)/\pi$ holds on shell. The metric and mass parameter are
\begin{align}
 \dd s^2&=-f(r)\dd\tau^2+\frac{\dd r^2}{f(r)}
       +r^2\dd\Omega_4^2,\\
 f(r)&=1+\frac{r^2}{2}\left(1-\sqrt{1-4g+\frac{4m}{r^5}-\frac{4e}{r^8}}\right),\label{metric}\\
 m(h)&=h^3+h+gh^5+e/h^3 .
\end{align}
The physical pressure is positive, and $0<4g<1$ on the nondegenerate AdS branch. The dimensionless radial free energy, up to an overall positive normalization, is
\begin{equation}
 F(r)=r^3+r+gr^5+\frac{e}{r^3}-\frac{\pi t}{4}(r^4+4r^2).\label{F}
\end{equation}
In particular, $F'=0$ gives the equation of state
\begin{equation}
 t=\frac{\pi p r+3/r+1/r^3-\pi q^2/r^7}
 {\pi(1+2/r^2)} .
\end{equation}
The entropy derivative is positive and $F''>0$ at a stationary point is equivalent to positive heat capacity at fixed $P,Q,\alpha$ when $T>0$. This criterion concerns radial thermodynamic variations, not spacetime perturbations.
The potential is the fixed-charge Gibbs potential of extended thermodynamics.

At three stationary radii $a<b<c$ with equal free energy $F_0$, the polynomial $r^3(F-F_0)$ has three double roots. Thus
\begin{align}
 r^3(F-F_0)&=gr^8-\frac{\pi t}{4}r^7+r^6-\pi t r^5
 +r^4-F_0r^3+e\nonumber\\
 &= (r-a)^2(r-b)^2(r-c)^2(gr^2+d_1r+d_0).\label{factor}
\end{align}
The residual quadratic is positive for $r>0$ (appendix~\ref{app}). All three radii are therefore global minima of the radial free energy within this spherical black-hole family; this does not establish dominance over other classes of saddles. Write $U=a+b+c$, $V=ab+bc+ca$ and $W=abc$.

An algebraic description of the entire triple line follows by introducing the shape variables
\begin{equation}
 u=V/U^2,\quad v=W/U^3,\quad w=v/u^2,\quad z=r/U .
\end{equation}
The normalized positive roots satisfy $z^3-z^2+uz-v=0$. In particular, $0<u<1/3$ and $0<w<1/3$ for distinct positive roots. Define
\begin{align}
 C_4&=3u^4-(3+2u)v^2,\\
 C_6&=v^2-(2+8u)v+3u^2+6u^3,\\
 C_7&=2[(u+2)v-3u^2],\\
 C_5&=2[v^2+(3u-u^2)v-3u^3],\\
 C_8&=3u^2-2v .
\end{align}
These are the corresponding coefficients of
\begin{equation}
 (z^3-z^2+uz-v)^2[v^2+2uvz+(3u^2-2v)z^2].
\end{equation}
Matching the $r^4,r^6,r^5,r^7$ terms of eq.~\eqref{factor} yields $U^2=C_6/C_4$, $C_5C_6=4C_7C_4$, with
\begin{equation}
 g=\frac{C_8C_4}{C_6^2},\quad
 t=-\frac{4C_7}{\pi C_6 U},\quad
 q^2=\frac{3U^6v^4}{\pi C_6}.\label{qt}
\end{equation}
For $v=wu^2$, the shape equation reduces to the cubic
\begin{align}
 E(u,w)={}&(w^4+7w^3)u^3
 +(23w^3-13w^2-18w)u^2\nonumber\\
 &+(22w^3-55w^2+15w+18)u
 -6w^2+15w-9=0.\label{E}
\end{align}
This representation avoids spurious degenerate solutions of the usual five simultaneous coexistence equations. The cubic discriminant for $z$ restricts the physical line to $w_-<w<w_+$, with $w_-\simeq0.293518491$ and $w_+\simeq0.315272246$. The corresponding charge interval is
\begin{equation}
 \begin{gathered}q_-<q<q_+,\qquad q_\pm=q(w_\pm),\\q_-\simeq0.0679799127,\qquad q_+\simeq0.0776214689.\end{gathered}\label{qinterval}
\end{equation}
This interval is close to the approximate range $(0.0680,0.0775)$ reported in Ref.~\cite{frassino}; the algebraic construction here resolves the endpoints more precisely. At the lower endpoint the intermediate and large radii merge, whereas at the upper endpoint the small and intermediate radii merge. Neither endpoint is a triple point with three distinct phases. Appendix~\ref{app} details the root count and the ordering in $q$.

\section{The tensor sector}
\label{sec:tensor}
\subsection{An exact criterion}
Let $\Tc(r)$ denote the Lovelock perturbation function, which is unrelated to the temperatures $T$ and $T_H$. Perturbations are decomposed in harmonics of $S^4$ with angular momentum $\ell$ and $J=\ell(\ell+3)$; tensor harmonics have $\ell\ge2$, vector harmonics $\ell\ge1$ and scalar harmonics $\ell\ge0$. For the metric~\eqref{metric},
\begin{equation}
 \Tc=\sqrt{S},\quad S=s_\infty^2r^6+4mr-\frac{4e}{r^2},\quad s_\infty^2=1-4g .
\end{equation}
At the horizon, $S(h)=h^2(h^2+2)^2>0$. Since $S'=6s_\infty^2r^5+4m+8e/r^3>0$ for $r\geq h$, both $S$ and $\Tc'$ remain positive throughout the exterior. The tensor perturbation equation of Ref.~\cite{takahashi2011} with the standard spherical tensor harmonics takes the form
\begin{align}
 -\frac{\dd^2\Psi}{\dd r_*^2}+V_T\Psi&=\omega^2\Psi,\quad
 \frac{\dd r_*}{\dd r}=\frac1f,\nonumber\\
 V_T&=J\frac{f}{r^2}c_T+\frac{1}{G_T}\frac{\dd^2G_T}{\dd r_*^2},\quad
 J=\ell(\ell+3),\quad \ell\ge 2,\label{master}\\
 c_T&=\frac{r\Tc''}{2\Tc'},\qquad G_T=r\sqrt{\Tc'} .
\end{align}
The eigenvalue of the negative tensor Laplacian on $S^4$ is $J-2$, whereas the angular factor in the master potential is $J$. Frequencies $\omega$ are dimensionless, with physical frequency $\omega/\sqrt\alpha$. The normalizable tensor perturbation fixes the boundary metric at infinity. The asymptotic inverse-square potential there is $6/(r_*^{\rm b}-r_*)^2$, so the standard normalizable extension has no ambiguous boundary term. The regular ingoing solution at the horizon decays in $r_*$ for an unstable mode. For compactly supported test functions (and by form closure),
\begin{equation}
 \langle \Psi,H_T\Psi\rangle=\int \!\dd r_*\left[
 \left|\partial_{r_*}\Psi-\Psi\partial_{r_*}\log G_T\right|^2+
 J\frac{f c_T}{r^2}|\Psi|^2\right].\label{ray}
\end{equation}
With time dependence $e^{-i\omega\tau}$, a negative eigenvalue $\omega^2=-\gamma^2$ corresponds to an exponentially growing mode with $\omega=i\gamma$, $\gamma>0$. Any growing mode obeying these boundary conditions is square integrable, so self-adjointness requires $\omega^2$ to be real. Thus $c_T\geq0$ on the exterior excludes growing tensor modes at every multipole. Conversely an open interval with $c_T<0$ provides a negative Rayleigh quotient at sufficiently large finite $\ell$.

The sign of $c_T$ is the sign of
\begin{align}
 N(r)&=2SS''-S'^2\nonumber\\
 &=24s_\infty^4r^{10}+192s_\infty^2mr^5-384s_\infty^2er^2-16m^2
 -\frac{256me}{r^3}+\frac{128e^2}{r^6}.\label{N}
\end{align}
It has derivative
\begin{equation}
 N'=240s_\infty^4r^9+192s_\infty^2r\,(5mr^3-4e)
       +768e\,(mr^3-e)/r^7 .
\end{equation}
Since $mh^3>e$ follows directly from the positive terms in $m(h)$, $N'>0$ for $r\geq h$. The full exterior tensor test is consequently reduced to a single evaluation $N(h)\geq0$. The opposite sign implies a tensor instability. At $N(h)=0$ the horizon characteristic coefficient is marginal, while $N(r)>0$ for every $r>h$. Equation~\eqref{ray} excludes negative tensor eigenvalues even at this marginal point; it does not imply strict hyperbolicity at the horizon.

The principal symbol of the tensor master equation, up to a positive factor in the exterior, is
\begin{equation}
 \mathcal P_T(\xi)=-\xi_\tau^2+\xi_{r_*}^2+\frac{fc_T}{r^2}\gamma^{ij}\xi_i\xi_j,
\end{equation}
where $\gamma^{ij}$ is the inverse unit-sphere metric. In a local static orthonormal frame the dispersion relation is $\Omega^2=k_{\hat r}^2+c_T|k_{\hat\Omega}|^2$. For $c_T<0$, purely angular covectors have imaginary frequencies relative to static time. Independently, a fixed smooth radial test function supported inside the negative interval has Rayleigh quotient $K+J\langle fc_T/r^2\rangle$, with finite $K$ independent of $J$. It becomes negative at sufficiently large $J$. These are complementary manifestations of the characteristic pathology discussed in Ref.~\cite{reall}; the spectral argument alone is not a general theorem on hyperbolicity. In particular no common hyperbolic evolution with respect to the static time is established there. This result is specific to the six-dimensional spherical Einstein branch and does not rely on a radial search of the effective potential.

\subsection{Onset of the instability along the triple line}
\begin{figure}[ht]
 \centering\includegraphics[width=\textwidth]{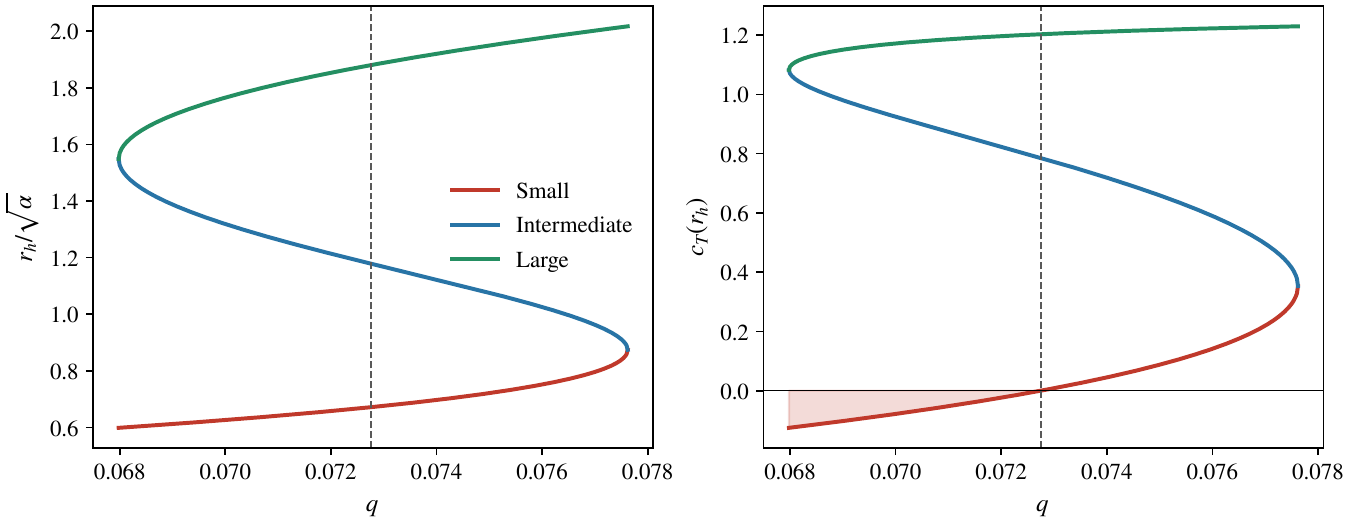}
 \caption{The algebraic triple line: coexisting radii (left) and tensor coefficient at the three horizons (right). The vertical line marks $q_*$; shading indicates the small phase with negative tensor coefficient.}
 \label{fig:triple}
\end{figure}

\begin{figure}[ht]
 \centering\includegraphics[width=.86\textwidth]{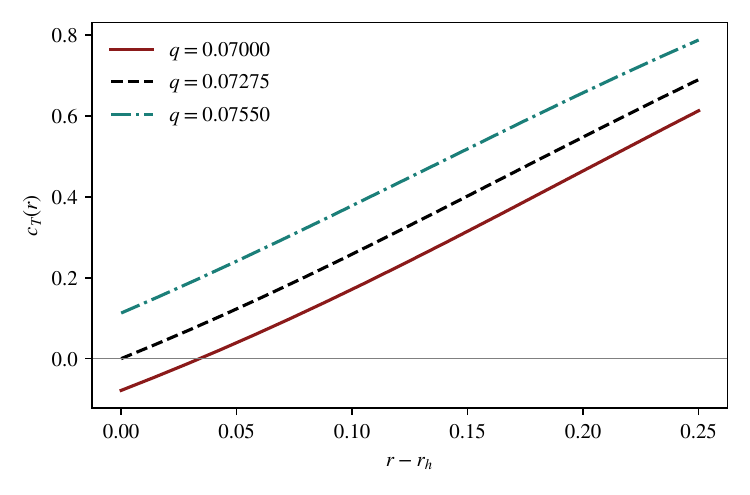}
 \caption{Tensor coefficient outside the horizon of the small phase at three points of the triple line. A negative region is attached to the horizon for $q<q_*$, shrinks to zero size at $q_*$, and is absent above it.}
 \label{fig:ct}
\end{figure}

Equations~\eqref{qt} and \eqref{N} imply a single sign crossing on the distinct triple line. The algebraic count is given in appendix~\ref{app}: the resultant for a coincident root of the shape, radius and tensor-sign equations has at most one physical root over the allowed interval. Exact rational interval evaluations on either side change the sign only for the smallest radius. The crossing is
\begin{equation}
 \begin{split}
 q_*&\simeq0.07275203847,\\
 (a,b,c)&\simeq(0.671897615,1.179049496,1.879744713),\\
 (p,t)&\simeq(0.07826217936,0.44889794185).
 \end{split}
\end{equation}
As shown in figures~\ref{fig:triple} and~\ref{fig:ct}, for $q<q_*$ the small phase fails the tensor test; for $q>q_*$ it passes strictly, and at $q=q_*$ it is marginal at the horizon with a nonnegative tensor operator. Both other phases have nonnegative tensor forms throughout. In particular this is not a claim that all thermodynamic triple points fail. It identifies precisely the part of the spherical coexistence family that cannot describe three tensor-stable phases.


\subsection{Published triple-point configurations}
Ref.~\cite{wei2021} uses two parameter sets at $Q=0.2$: $\alpha=1.06$ for the phase diagram and $\alpha=1.080978$ for the stochastic-dynamics example. Table~\ref{tab:examples} gives the reconstructed triple solutions. Both have three global radial minima, but only the second has a tensor-unstable small phase. Its lowest unstable multipole is $\ell=22$, with dimensionless ratio $\gamma_{\rm phys}/T_H\simeq0.220$, corresponding to an e-folding time of approximately $4.55\,T_H^{-1}$. This does not affect the radial Smoluchowski calculation as a statement about the free-energy landscape. The tensor instability nevertheless precludes interpreting the small black hole in the second example as a linearly stable metastable geometry of the classical field equations.

\begin{table}[ht]
 \centering
 \caption{Triple-point control and dynamics examples of Ref.~\cite{wei2021}, with $Q=0.2$, $G_6=1$ and metric coupling $\alpha=6\alpha_{\rm GB}$. Radii, pressure and temperature are in its original conventions; $c_T=r\mathcal T^{\prime\prime}/(2\mathcal T^\prime)$ is dimensionless.}
 \label{tab:examples}
 \begin{tabular}{lrr}
 \toprule
 Quantity & $\alpha=1.06$ & $\alpha=1.080978$\\
 \midrule
 $P$ & 0.01844475 & 0.01816437\\
 $T$ & 0.10898948 & 0.10800002\\
 $r_s$ & 0.69885668 & 0.66716219\\
 $r_i$ & 1.19708593 & 1.31382039\\
 $r_l$ & 1.94772346 & 1.88445177\\
 $c_T(r_s)$ & $+0.0120750$ & $-0.0525748$\\
 $c_T(r_i)$ & $+0.7671448$ & $+0.8741995$\\
 $c_T(r_l)$ & $+1.2057679$ & $+1.1858455$\\
 \bottomrule
 \end{tabular}
\end{table}

\section{Finite-multipole onset}
\label{sec:onset}
\subsection{The asymptotic law}
The limit studied here depends on the local tensor equation and the exterior positivity assumptions stated below, rather than on a particular Lovelock order. Let $D=n+2$ with $n\ge3$, $J=\ell(\ell+n-1)$, and $\Tc(r)=r^{n-1}W'(\psi)$, where $\psi=(1-f)/r^2$ and $W$ is the Lovelock polynomial. Static tensor perturbations $\chi$ of the metric obey \cite{takahashisoda,takahashi2011}
\begin{equation}
 (fr^2\Tc'\chi')'=Jw_T\,\chi,\qquad w_T=\frac{r\Tc''}{n-2}=\Tc'c_T,\qquad c_T=\frac{r\Tc''}{(n-2)\Tc'},\label{static}
\end{equation}
and for $\Tc'>0$ a tensor negative mode exists if and only if the form
\begin{equation}
 Q_J[\chi]=\int_h^\infty\dd r\,\big(fr^2\Tc'\,\chi'^2+Jw_T\,\chi^2\big)\label{QJ}
\end{equation}
is negative on a compactly supported test function in the exterior. We impose the normalisable Friedrichs boundary condition and assume discrete negative spectrum. Treating $J$ as continuous, define
\begin{equation}
 J_c^{(m)}=\inf\{J\ge0:\mathrm{ind}_{-}(Q_J)\ge m+1\},\qquad m=0,1,\dots
\end{equation}
where $\mathrm{ind}_{-}$ counts independent negative directions and $J_c=J_c^{(0)}$. The distinction between regular static solutions and normalisable growing modes is discussed in appendix~\ref{app:onset}.

In this section $m$ labels the radial level (except in the background mass term), and $k$ denotes the horizon derivative of $c_T$. We consider a jointly smooth family of backgrounds $f_\delta,\Tc_\delta$, $0\le\delta\le\delta_0$, with horizon $h_\delta\to h_*>0$, with uniformly bounded mixed derivatives on a fixed horizon neighbourhood (in particular, the differentiated Taylor remainders in appendix~\ref{app:onset} are uniform), satisfying three conditions:
\begin{enumerate}
\item[(H1)] $f>0$ for $r>h$, $\Tc'>0$ for $r\ge h$, and $f'(h)$ has a positive limit;
\item[(H2)] $c_T(h)=-\delta$ and $k=\partial_rc_T(h)$ has a positive limit;
\item[(H3)] for each sufficiently small fixed $x_1>0$ there exist $\delta_1(x_1),c_0(x_1),t_0(x_1)>0$ such that, for $0\le\delta\le\delta_1(x_1)$ and $r-h_\delta\ge x_1$, one has $c_T(r)\ge c_0(x_1)$ and $\Tc'(r)\ge t_0(x_1)\Tc'(h_\delta)$.
\end{enumerate}
Define $\kappa_c^{(m)}=\delta\sqrt{J_c^{(m)}}/(h\sqrt{f'(h)k})$, with $h$, $f'$ and $k$ evaluated on the detuned background.

Under these conditions the radial thresholds approach, as $\delta\to0^+$,
\begin{equation}
 \kappa_c^{(m)}\longrightarrow 2m+1\qquad(m=0,1,2,\dots),\label{ladder}
\end{equation}
and each fixed radial level has the expansion
\begin{equation}
\begin{gathered}
 \kappa_c^{(m)}=2m+1+\delta\,\lambda^{(m)}+O(\delta^2),\\
 \lambda^{(m)}=\frac{A(m^2+m+1)+C(3m^2+3m+1)}{2(2m+1)},\\
 A=\frac1k\left(\frac{f''(h)}{2f'(h)}+\frac2h\right),\qquad C=\frac{c_T''(h)}{2k^2}.
\end{gathered}
\label{nlo}
\end{equation}
where $A,C$ are evaluated at $\delta=0$. In particular the notation $\lambda^{(0)}=A/2+C/2$ denotes the ground-level correction. The Lovelock couplings and the dimension enter only through $h$, $f'(h)$, $f''(h)$, $k$ and $c_T''(h)$. For $\kappa=\delta\sqrt J/(h\sqrt{f'k})$ fixed away from odd integers, the number of independent radial negative directions at multipole $J$ is the number of positive odd integers below $\kappa$.

The origin of the sequence $1,3,5,\dots$ is simple. In the variable $y=k(r-h)/\delta$ the negative region $c_T<0$ becomes the interval $0<y<1$, and as $\delta\to0$ at fixed $\kappa$ the static equation reduces to
\begin{equation}
 -(y\partial_y)^2\chi+\kappa^2(y^2-y)\chi=0 .\label{morse}
\end{equation}
This is a Morse (Laguerre) problem, whose regular solutions decay only for $\kappa=2m+1$, with $\chi=e^{-\kappa y}L_m(2\kappa y)$. The limit of the thresholds and all fixed-level first corrections, including control of the outer region and of the remainder, are derived in appendix~\ref{app:onset}.

\subsection{The triple line}
For the six-dimensional family the hypotheses hold along the triple line near $q_*$: $N'>0$ on the exterior (section~\ref{sec:tensor}) gives (H2) and (H3). Uniformity of (H3) follows from compactness away from the zero and the uniform AdS asymptotics $c_T\to1$, $\Tc'\sim3s_\infty r^2$. At the crossing $\delta\simeq32.90886(q_*-q)$, $f'(h)\simeq1.41025448$ and $k\simeq2.31499215$, hence
\begin{equation}
 \ell_{\rm crit}(q_*-q)\longrightarrow0.03689043,\label{scale}
\end{equation}
where $J_c=\ell_{\rm crit}(\ell_{\rm crit}+3)$ and $\ell_{\rm crit}$ is treated as continuous. The first unstable physical multipole is $\lfloor\ell_{\rm crit}\rfloor+1$. The first three correction coefficients are $\lambda^{(0)}=0.821286443$, $\lambda^{(1)}=1.181426905$ and $\lambda^{(2)}=1.798053852$.

\begin{figure}[ht]
 \centering\includegraphics[width=.6\textwidth]{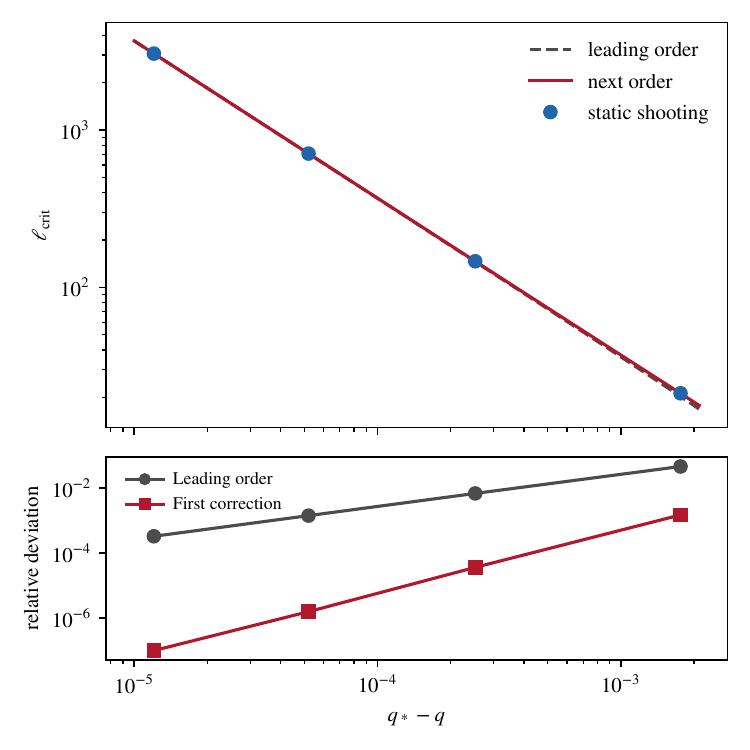}
 \caption{Static shooting thresholds compared with the leading law and with eq.~\eqref{nlo}. Lower panel: absolute relative deviations from the shooting values, with grey circles for the leading law and red squares for the first correction, eq.~\eqref{nlo}. The finite-threshold values are independent checks of the analytic onset law.}
 \label{fig:onset}
\end{figure}

The finite thresholds are determined by the regular source-free static solution of eq.~\eqref{static}, with $\chi(h)=1$, $\chi'(h)=Jc_T(h)/[h^2f'(h)]$. A node of the regular solution signals a negative mode by Sturm comparison; the following values are illustrative evaluations of this boundary-value problem, independent of the asymptotic law. Table~\ref{tab:threshold} and figure~\ref{fig:onset} give the results. For the stochastic example the first unstable integer is $\ell=22$.

\begin{table}[ht]
 \centering
 \caption{Continuous tensor onset of the small phase on the triple line, $q<q_*$, and dimensionless scaled threshold in the charge convention of Ref.~\cite{frassino}. The first unstable physical multipole is $\lfloor\ell_{\rm crit}\rfloor+1$.}
 \label{tab:threshold}
 \begin{tabular}{rrr}
 \toprule
 $q$ & $\ell_{\rm crit}$ & $\ell_{\rm crit}(q_*-q)$\\
 \midrule
 0.07099287735 & 21.24465 & 0.03737276\\
 0.07250000000 & 146.74387 & 0.03698510\\
 0.07270000000 & 709.29842 & 0.03691081\\
 0.07274000000 & 3064.77277 & 0.03689519\\
 \bottomrule
 \end{tabular}
\end{table}
At detunings $q_*-q$ of $10^{-5}$, $3\times10^{-6}$ and $10^{-6}$, the ratio $(\kappa_c-1)/\delta$ approaches the analytic limit through the values $0.82146$, $0.82134$ and $0.82130$. Independent radial matching checks change the first threshold by less than $10^{-9}$ in relative terms; this is a convergence check, not an interval enclosure.

At a fixed unstable geometry, the lowest tensor eigenvalue $E_\ell$ obeys
\begin{equation}
 \lim_{\ell\to\infty}E_\ell/J=\min_{r>h}\frac{f(r)c_T(r)}{r^2}<0.
\end{equation}
The lower bound follows from eq.~\eqref{ray}; a localised test function gives the matching upper bound. Growth times therefore tend to zero at short angular wavelength, which is the expected manifestation of the loss of hyperbolicity \cite{takahashi2012,reall}.

\subsection{Higher dimensions and higher Lovelock order}
To test the dimension and theory independence of eqs.~\eqref{ladder} and~\eqref{nlo} we take $W(\psi)=\psi+a_2\psi^2+a_3\psi^3+a_4\psi^4$, with the background fixed by
\begin{equation}
 W(\psi)=\frac{m}{r^{n+1}}-\frac{e}{r^{2n}}+\Lambda_0,\qquad h=\tfrac12,
\end{equation}
on the branch continuously connected to Einstein gravity, and vary $e$ through the value $e_*$ at which $c_T(h)=0$. The three examples are listed in table~\ref{tab:lovedata}. For all three examples, conditions (H1)--(H3) follow from global algebraic bounds on the physical branch in a sufficiently small neighbourhood of $e_*$. The critical charge parameter is the unique positive root of a quadratic polynomial. The proof, including explicit rational coefficient bounds, is given in appendix~\ref{app:lovelock}. 
\begin{table}[ht]
\centering
\caption{Higher-dimensional examples ($a_1=1$) and the coefficient predicted by eq.~\eqref{nlo}. Here $c_2=c_T^{\prime\prime}(h)$ at the crossing.}
\label{tab:lovedata}
\small
\begin{tabular}{lccc}
\toprule
 & Gauss--Bonnet & third order & fourth order\\
\midrule
$D$ & $8$ & $8$ & $10$\\
$(a_2,a_3,a_4)$ & $(1,0,0)$ & $(1,0.25,0)$ & $(0.8,0.2,0.02)$\\
$\Lambda_0$ & $-0.05$ & $-0.04$ & $-0.03$\\
$e_*$ & $6.196695\times10^{-4}$ & $1.057949\times10^{-4}$ & $1.614827\times10^{-5}$\\
$f'(h)$ & $3.09218$ & $1.95508$ & $2.90194$\\
$k$ & $2.27446$ & $3.62765$ & $9.65661$\\
$c_2$ & $-15.12747$ & $-0.27675$ & $-43.70983$\\
$\lambda^{(0)}$ & $0.03786$ & $0.53324$ & $0.11442$\\
\bottomrule
\end{tabular}
\end{table}
Table~\ref{tab:d8} compares $\lambda^{(0)}$ with thresholds computed from the exact equation \eqref{static}, and table~\ref{tab:ladder} tests the ladder \eqref{ladder} for the first three radial levels.
\begin{table}[ht]
\centering
\caption{Onset in the higher-dimensional examples. Two discretisations agree to the digits shown, up to one unit in the last place.}
\label{tab:d8}
\begin{tabular}{llccc}
\toprule
example & $e/e_*-1$ & $\delta$ & $\ell_{\rm crit}$ & $(\kappa_c-1)/\delta$\\
\midrule
Gauss--Bonnet, $D=8$ & $0.05$ & $0.0078009$ & $169.429$ & $0.0428$\\
 & $0.01$ & $0.0015654$ & $846.501$ & $0.0389$\\
 & $0.002$ & $0.0003133$ & $4231.80$ & $0.0381$\\
 & limit & & & $0.03786$\\
\midrule
third order, $D=8$ & $0.05$ & $0.0057010$ & $233.202$ & $0.5205$\\
 & $0.01$ & $0.0011439$ & $1163.71$ & $0.5306$\\
 & $0.002$ & $0.0002289$ & $5816.22$ & $0.5327$\\
 & limit & & & $0.53324$\\
\midrule
fourth order, $D=10$ & $0.05$ & $0.0159715$ & $163.434$ & $0.1164$\\
 & $0.01$ & $0.0032258$ & $818.221$ & $0.1148$\\
 & $0.002$ & $0.0006464$ & $4092.20$ & $0.1145$\\
 & limit & & & $0.11442$\\
\bottomrule
\end{tabular}
\end{table}
\begin{table}[ht]
\centering
\caption{Radial levels $\kappa_c^{(m)}$; the limits are $1$, $3$, $5$.}
\label{tab:ladder}
\begin{tabular}{lcccc}
\toprule
example & $\delta$ & $m=0$ & $m=1$ & $m=2$\\
\midrule
Gauss--Bonnet, $D=8$ & $0.003128$ & $1.00012$ & $2.99708$ & $4.99469$\\
 & $0.000626$ & $1.00002$ & $2.99941$ & $4.99893$\\
third order, $D=8$ & $0.002286$ & $1.00121$ & $3.00118$ & $5.00165$\\
 & $0.000458$ & $1.00024$ & $3.00024$ & $5.00033$\\
fourth order, $D=10$ & $0.006436$ & $1.00074$ & $2.99976$ & $4.99927$\\
 & $0.001292$ & $1.00015$ & $2.99995$ & $4.99985$\\
\bottomrule
\end{tabular}
\end{table}
These computations share eq.~\eqref{static} with the analytic derivation, so they test the asymptotic analysis and not that equation. As a separate check we linearised the Gauss--Bonnet field equations in $D=8$ directly for a planar static tensor perturbation: the result is proportional to eq.~\eqref{static}, with the same constant for independent choices of $(\chi,\chi',\chi'')$. These examples are not claimed to contain canonical triple points.

The horizon derivatives are obtained by implicit differentiation of the background polynomial. A Rayleigh--Ritz evaluation in the Laguerre basis independently reproduces the first three static thresholds to the displayed precision. Table~\ref{tab:ladder-nlo} compares the analytic corrections with the corresponding finite-detuning secant slopes. These checks illustrate convergence to the analytic law; the remainder is established in appendix~\ref{app:onset}.
\begin{table}[ht]
\centering
\caption{First three radial corrections $\lambda^{(m)}$ from eq.~\eqref{nlo}, compared with $(\kappa_c^{(m)}-2m-1)/\delta$ from the independent Laguerre calculation at the indicated detuning.}
\label{tab:ladder-nlo}
\begin{tabular}{lrrrr}
\toprule
geometry & $\delta$ & $m=0$ & $m=1$ & $m=2$\\
\midrule
six-dimensional triple line & limit & $0.821286$ & $1.181427$ & $1.798054$\\
& $6.58{\times}10^{-5}$ & $0.821322$ & $1.181500$ & $1.798166$\\
Gauss--Bonnet, $D=8$ & limit & $0.037863$ & $-0.936876$ & $-1.701522$\\
& $1.57{\times}10^{-4}$ & $0.037962$ & $-0.936742$ & $-1.701328$\\
third order, $D=8$ & limit & $0.533243$ & $0.526233$ & $0.733922$\\
& $1.14{\times}10^{-4}$ & $0.532979$ & $0.525800$ & $0.733241$\\
fourth order, $D=10$ & limit & $0.114417$ & $-0.041829$ & $-0.121058$\\
& $3.23{\times}10^{-4}$ & $0.114457$ & $-0.041623$ & $-0.120706$\\
\bottomrule
\end{tabular}
\end{table}

\begin{figure}[ht]
\centering\includegraphics[width=\textwidth]{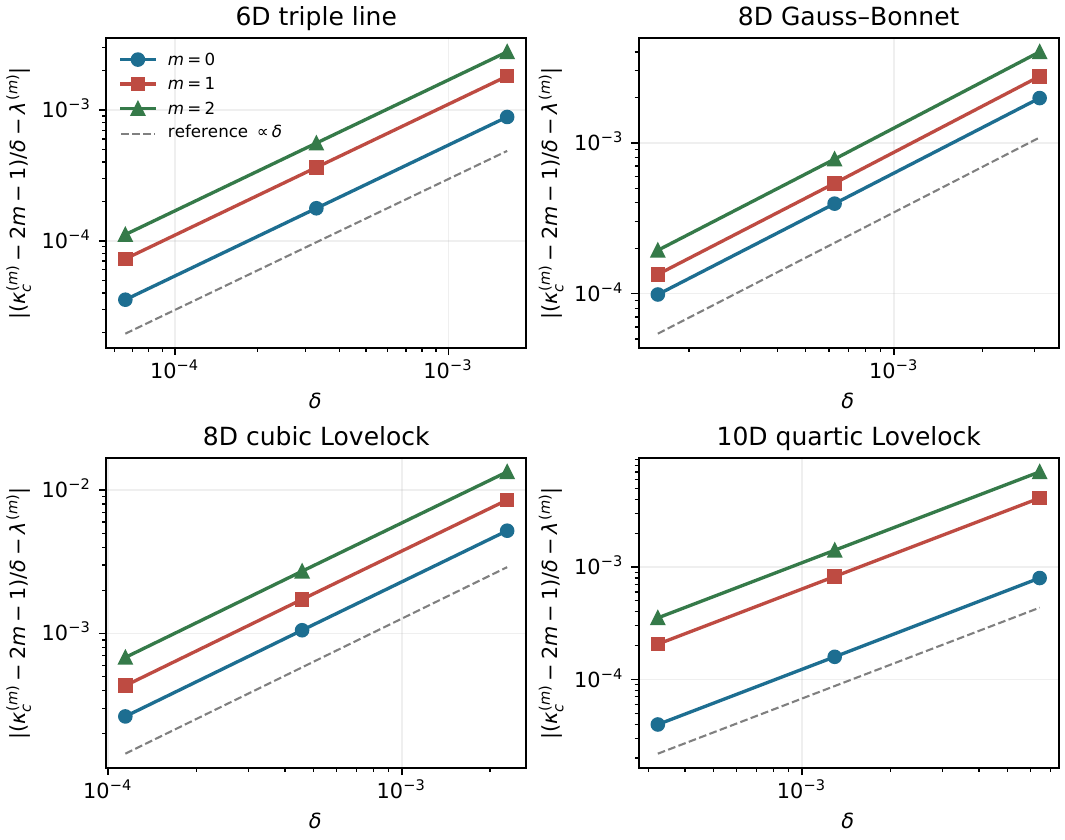}
\caption{Convergence of the computed secant slopes to the analytic first corrections for the first three radial levels in four examples. The dashed lines indicate linear scaling in $\delta$, consistent with an $O(\delta^2)$ correction to $\kappa_c^{(m)}$. The finite-detuning values are independent Laguerre-basis evaluations.}
\label{fig:ladder-correction}
\end{figure}

\subsection{Physical implications of the onset}
\label{sec:fate}
Two consequences follow from the linear analysis; a related nonlinear question remains open.

\emph{Saddle-point interpretation.} For fixed $\delta>0$, $Q_J$ is negative for some test function at every $J>J_c$, hence for infinitely many harmonics. For static tensor perturbations, which are free of gauge modes and constraints, the quadratic Euclidean action is a positive multiple of $Q_J$. The small black hole with $q<q_*$ therefore has infinite Morse index: the Gaussian integral about it cannot be defined by rotating a finite number of integration contours, and the usual finite-index treatment of the one-loop saddle is not justified (a regulator or genuinely different contour would require a separate prescription). Equality of the on-shell free energies on this part of the triple line is then not a coexistence of three controlled semiclassical saddles. This is a statement about classical Gauss--Bonnet theory, subject to the effective-theory caveat of section~\ref{sec:disc}.

\emph{Static modes.} For each fixed radial level $m$, regular static tensor solutions occur at charges approaching $q_*$ from below as $\ell$ increases, with $q_*-q=O((2m+1)/\ell)$ (appendix~\ref{app:onset}).

\emph{Deformed solutions remain open.} A zero mode is a candidate bifurcation point, not a proof that a branch of non-spherical solutions exists. In the large-$D$ expansion, deformed static solutions do emanate from the edge of the instability of charged de Sitter Gauss--Bonnet black holes \cite{chenli}. That argument does not carry over to AdS. The linearised static operator contains $c_T\Delta_{S^4}$ together with $f\partial_r^2$ and fails to be elliptic where $c_T<0$, so a Fredholm property of the gauge-fixed full static operator cannot be inferred by the usual elliptic argument. We have not constructed such a branch, and we do not know the endpoint of the instability.

\section{The tensor boundary beyond triple coexistence}
\label{sec:surface}
The horizon test is not confined to the triple line. Set $X=h^2$ and $\mathcal N=h^6N(h)/8$. Substitution of the mass in eq.~\eqref{metric} gives
\begin{align}
\mathcal N&=C(X,g)-L(X,g)e-18e^2,\\
C&=X^4\big[(3-50g^2)X^4+(24-100g)X^3
 +(22-100g)X^2-4X-2\big],\\
L&=(24-60g)X^4+36X^3+36X^2 .
\end{align}
For every $0<4g<1$, $L>0$, so $\partial_e\mathcal N=-L-36e<0$. At fixed $h,g$ it is the numerator determining the tensor sign, rather than necessarily $c_T$ itself, that decreases strictly with charge squared $e$. If $C<0$ no nonnegative charge passes the tensor test; if $C\geq0$, it passes precisely for
\begin{equation}
0\leq e\leq e_T(X,g)=\frac{\sqrt{L^2+72C}-L}{36}.
\end{equation}
The physical domain additionally requires $0\leq e<X^2(5gX^2+3X+1)/3$ (positive Hawking temperature). Together with the equation of state this gives a parametric tensor boundary in $(t,p,q)$; it need not be single-valued in temperature. In the neutral flat limit the polynomial reduces to $3X^4+24X^3+22X^2-4X-2=0$, with one positive root, $h=0.5756612$. For comparison, choosing $g=0.04917$ within the triple-line coupling range but setting $e=0$, the neutral AdS threshold is $h=0.6139724$. For $\sqrt{3/50}\le g<1/4$ every nonzero coefficient of $C/X^4$ is negative. Thus $\mathcal N<0$ for every physical spherical horizon and $e\ge0$, including the neutral case. For $0<g<\sqrt{3/50}$, Descartes' rule gives exactly one positive root of $C/X^4$. In our pressure convention the former range starts at $p=\sqrt6/(2\pi)$. The neutral criterion is consistent with the earlier tensor-instability analyses \cite{dotti1,dotti2,konoplya}; the charged coexistence classification is not a new instability mechanism.

The thermodynamic critical locus follows from $\partial_h t=\partial_h^2 t=0$ at fixed $g,e$, and is
\begin{equation}
g_c=\frac{63X^2-48X+20}{20X^2(7X+30)},\quad
e_c=\frac{X^2(X-2)^2}{4(7X+30)},\quad
t_c=\frac{4(9X+4)}{\pi\sqrt X(7X+30)}.
\end{equation}
On this locus the tensor numerator factorises exactly as
\begin{equation}
 \mathcal N_c=\frac{X^4(X+2)^2}{(7X+30)^2}\,
 \bigl(147X^4+1806X^3+3316X^2+1192X-1472\bigr).
\end{equation}
The quartic increases strictly for $X>0$. Its unique positive root is $X_{\rm d}\simeq0.4672213394$. At this intersection
\begin{equation}
\begin{aligned}(h,g)&\simeq(0.6835359094,0.0779725301),\\
(q,t)&\simeq(0.0606635505,0.4593745979).\end{aligned}
\end{equation} This is a genuine radial critical equilibrium, not just an inflection of the temperature. In fact $r^3[F(r)-F(h)]=(r-h)^4 D_4(r)/[20h^4(7h^2+30)]$ there, where, with $X=h^2$,
\begin{align}
D_4(r)={}&(63X^2-48X+20)r^4
 +8h(9X^2-34X+10)r^3\nonumber\\
&+50X(X-2)^2r^2+20h^3(X-2)^2r+5X^2(X-2)^2 .
\end{align}
Its coefficients are approximately $11.3260$, $-21.4404$, $54.8847$, $15.0063$, and $2.56433$. The quadratic formed from the first three coefficients has negative discriminant and positive leading coefficient; the last two are positive. These strict inequalities follow also by rational interval substitution $0.46722<X<0.46723$. Hence $D_4>0$ on $r>0$. By continuity there are genuine radial critical points with $X<X_{\rm d}$, and nearby first-order coexistence states, that have negative tensor sign. At such points an equilibrium critical interpretation within the exact spherical gravity model fails even though the canonical free energy has the requisite degenerate minimum.

\begin{figure}[!p]
\centering\includegraphics[width=.966\textwidth]{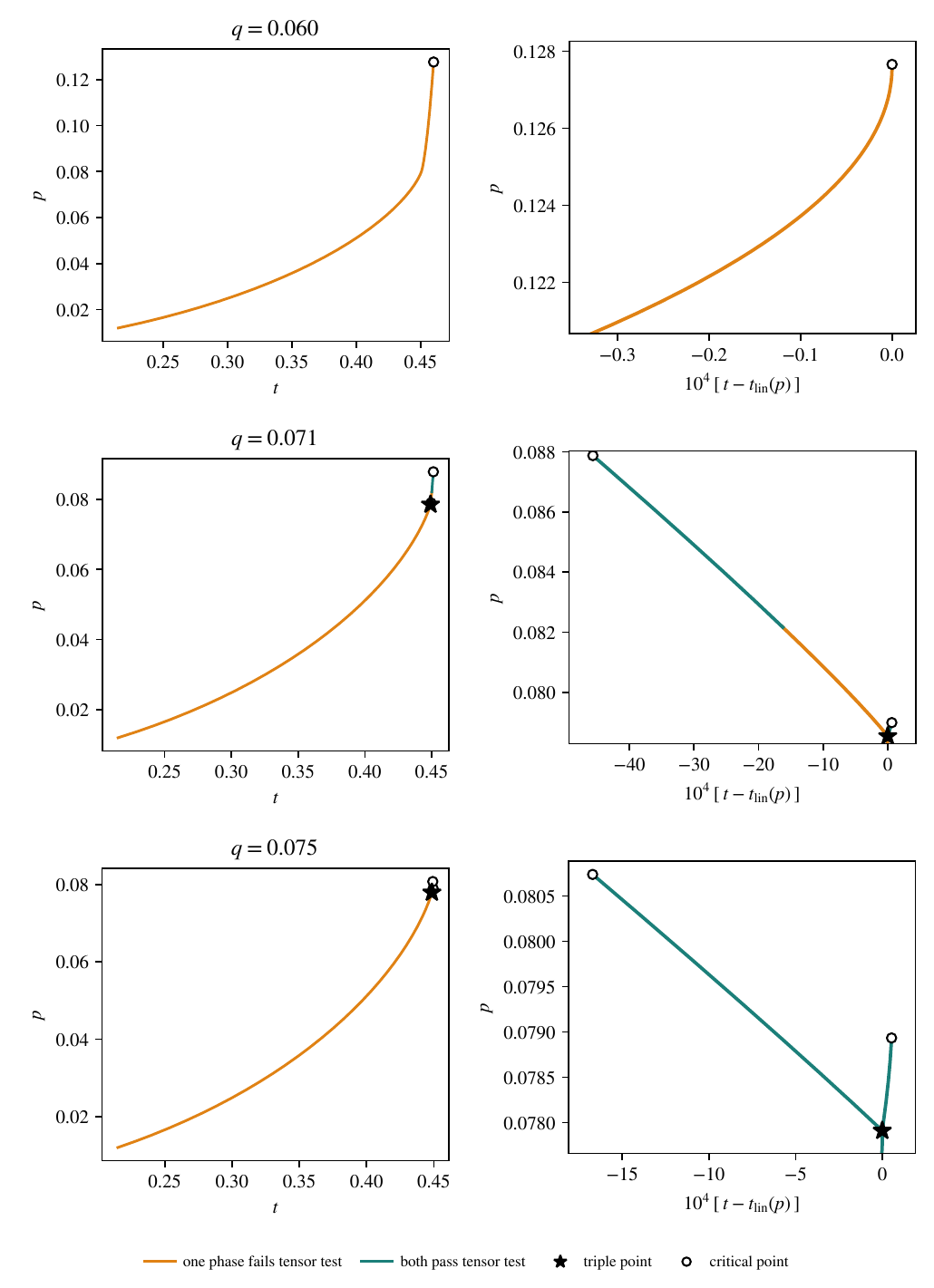}
\caption{Each row shows coexistence at fixed $q$ (left) and endpoint detail after subtracting a local linear fit $t_{\rm lin}(p)$ (right). Colours indicate whether the radial minima pass the tensor criterion, not full mode stability outside the triple line. The narrow doubly unstable segment at $q=0.060$ is not resolved at these plot scales; see table~\ref{tab:segment}.}
\label{fig:map}
\end{figure}

For ordinary two-phase coexistence one may choose the two radii $a<b$ and solve
\begin{equation}
\begin{pmatrix}
5a^4&-3/a^4&-(4a^3+8a)\\
5b^4&-3/b^4&-(4b^3+8b)\\
a^5-b^5&a^{-3}-b^{-3}&-(a^4-b^4+4a^2-4b^2)
\end{pmatrix}
\begin{pmatrix}g\\e\\\pi t/4\end{pmatrix}=
-\begin{pmatrix}3a^2+1\\3b^2+1\\a^3-b^3+a-b\end{pmatrix}.
\end{equation}
The coefficient matrix is invertible for every $0<a<b$: with $U_2=a+b$ and $V_2=ab$, its determinant is $(a-b)^4\mathcal K/(a^4b^4)$, where
\begin{align*}
\mathcal K={}&3U_2^4(U_2^2-2V_2)^2+2V_2^2(3U_2^4-4V_2^2)\\
 &+36U_2^4(U_2^2-2V_2)+8V_2^2(U_2^2+2V_2)>0 .
\end{align*}
The inequality follows from $U_2^2\ge4V_2>0$. This gives an algebraic parametrization of the surface; the positive-temperature and global-minimum conditions must still be imposed. Global radial coexistence can be selected by the positivity of $r^3(F-F(a))/(r-a)^2(r-b)^2$ for all $r>0$ (a quartic); equivalently one compares the free energy at all positive stationary radii. Intersecting with $\mathcal N=0$ gives the tensor boundary on coexistence. Figure~\ref{fig:map} shows three fixed-charge slices, selecting positive pressure, temperature and global radial minima by the stationary-root comparison. An exact example of doubly unstable coexistence is obtained by taking $a=84/125$ and $b=683/1000$ in the linear system above. This fixes $g,e,\pi t/4$ as rational numbers, with $(p,q,t)\simeq(0.1278390,0.05996075,0.46008921)$ and $c_T(a)\simeq-0.02014995$, $c_T(b)\simeq-0.00326023$. To certify global coexistence, write
\[
 \frac{r^3[F(r)-F(a)]}{(r-a)^2(r-b)^2}
 =d_4r^4+d_3r^3+d_2r^2+d_1r+d_0 .
\]
Exact rational substitution gives $d_4>0$, $d_3^2-4d_4d_2<-0.104$, and $d_1,d_0>0$; also $g,e,t>0$ and $\mathcal N(a^2,g),\mathcal N(b^2,g)<0$. Thus both radii are genuine global radial minima with equal free energy, but both have a tensor instability. The other sampled transitions include those connecting one excluded and one tensor-stable solution. The sampling is illustrative rather than an exhaustive count of all intersections; the polynomial and linear system specify the surfaces exactly. The curves are not a corrected phase diagram: a different, possibly nonspherical saddle may dominate once a spherical phase is excluded.
At $q=0.060$ the sampled doubly unstable segment is very narrow: table~\ref{tab:segment} gives interior examples. The lower boundary is approximately $p=0.127597715$, where one phase becomes tensor marginal, and the upper boundary is approximately $p=0.127658749$, where the two radii merge. Neither boundary is a pair of distinct, strictly tensor-unstable phases. These estimates are illustrative, not an exhaustive algebraic count of the intersections.
\begin{table}[ht]
\centering
\caption{Coexisting phases at $q=0.060$ on the segment where both fail the tensor criterion, $c_T(r_h)<0$. Pressures are exact inputs. The other columns are rounded after solving the equal-temperature and equal-free-energy conditions.}
\label{tab:segment}
\small\setlength{\tabcolsep}{3pt}\begin{tabular}{cccccc}
\toprule
$p$ & $t$ & $r_{\rm s}$ & $r_{\rm l}$ & $c_T(r_{\rm s})$ & $c_T(r_{\rm l})$\\
\midrule
0.127610 & 0.460046826 & 0.671487104 & 0.684235149 & $-0.02079709$ & $-0.00120926$\\
0.127622 & 0.460048346 & 0.672306183 & 0.683373671 & $-0.01954785$ & $-0.00254283$\\
0.127634 & 0.460049866 & 0.673277842 & 0.682359623 & $-0.01806427$ & $-0.00411073$\\
0.127646 & 0.460051385 & 0.674538672 & 0.681056416 & $-0.01613652$ & $-0.00612279$\\
\bottomrule
\end{tabular}
\end{table}

\section{Vector and scalar sectors and linear stability}
\label{sec:full}
\subsection{Operators, domains and the meaning of stability}
In every sector the linearised equations take the form $\partial_\tau^2X+HX=0$, with $H=-\Ds^2+V(r)$, $\Ds=f\partial_r=\partial_{r_*}$, and $V$ a real symmetric matrix. For a growing ingoing mode the radial solution decays at the horizon. Self-adjointness then requires real $\omega^2$, so growth implies $\omega^2<0$. The Hilbert space is $L^2(\dd r_*)$ with $\langle X,Y\rangle=\int\dd r_*X^\dagger Y$. The horizon lies at $r_*=-\infty$, where $V\to0$; the boundary lies at a finite value $r_*^{\rm b}$, and we write $x=r_*^{\rm b}-r_*\simeq1/(f_\infty r)$ with $f_\infty=(1-\sqrt{1-4g})/2$. We take $H$ to be the Friedrichs extension of the operator on smooth functions of compact support. If $\langle X,HX\rangle\ge0$ on that core, the extension is non-negative, its spectrum contains no $\omega^2<0$, and there is no normalisable mode growing as $e^{\gamma\tau}$. This is linear mode stability under the boundary conditions of section~\ref{sec:bc}. It does not exclude stationary deformations of the background, and it says nothing about nonlinear stability.

\subsection{Vector sector}
\label{sec:vector}
For a transverse harmonic $V_i$, write $\delta g_{ai}=r^2h_a V_i$ and $\delta A_i=\mathsf B V_i$. The background flux $Q_{\rm e}=r^4\partial_r A_\tau$, with $Q_{\rm e}^2=6e=\varepsilon^2/2$, mixes the two transverse fields. Here $\varepsilon=\sqrt{12e}$. The vector energy can be written as a sum of squares for every $\ell\ge2$ when $\Tc,\Tc'>0$. The dipole carries one propagating Maxwell amplitude with nonnegative energy. Appendix~\ref{ap:vector} gives both reductions.

\subsection{Scalar master system}\label{masters}
For $\ell\ge2$ set $\mu=J-4$ and $\varepsilon=\sqrt{12e}$. The two scalar variables obey $H_{\rm s}(\Psi,\zeta)^{\sf T}=\omega^2(\Psi,\zeta)^{\sf T}$ with \cite{takahashi2012}
\begin{equation}
 H_{\rm s}=-\Ds^2+\begin{pmatrix}V_g&V_c\\V_c&V_{em}\end{pmatrix},\qquad
 V_g=W_g+\frac{\Ds^2\Phi}{\Phi},\quad V_{em}=W_e+\frac{\Ds^2\chi}{\chi},
\end{equation}
where $\Phi=r\sqrt{\Tc'}/(\Ac\Tc)$, $\chi=1/r$,
\begin{equation}
\Ac=2\mu+\frac{4}{\Tc}\left(5m-\frac{8e}{r^3}\right),
\end{equation}
and
\begin{align}
 W_g&=\frac{Jf}{4r}\left(\frac{4\mu\Tc'}{\Ac\Tc}-\frac{\Tc''}{\Tc'}\right)
 +\frac{8\varepsilon^2f^2}{\Ac\Tc r^4}\,\partial_r\ln\frac{f\Tc'}{r^2(\Ac\Tc)^2},\\
 W_e&=\frac{Jf}{r^2}\left(1+\frac{4\varepsilon^2}{\Ac\Tc r^3}\right)
 +\frac{8\varepsilon^2f^2}{\Ac\Tc r^4}\,\partial_r\ln\frac{r^6(\Ac\Tc)^2}{f},\\
 V_c&=\frac{\sqrt{\mu}\,\varepsilon\sqrt{\Tc'}}{2r^2\Ac}\left[-\frac{4Jf}{r\Tc}
 +\frac{8f^2}{\Tc}\,\partial_r\ln\frac{f\Tc'}{r^2(\Ac\Tc)^2}\right].
\end{align}
In terms of the scalar amplitudes $\phi$ and $B$ of Ref.~\cite{takahashi2012},
\begin{equation}
 \Psi=\frac{r\sqrt{\Tc'}}{\Ac}\,\phi,\qquad
 \zeta=\frac{1}{2r\sqrt{\mu}}\left(B-\frac{4\varepsilon}{\Ac}\phi\right).
\end{equation}
Appendix~\ref{sec:recon} reconstructs the perturbations for $\omega\ne0$ and uses the linearised Bianchi identity to recover the remaining constraints. This includes every exponentially growing mode.

Before turning to finite multipoles we record the eikonal test. The scalar high-multipole coefficient is proportional to $2\Tc'^2-\Tc\Tc''=(3S'^2-2SS'')/(4\Tc^2)$, and for $S=s_\infty^2r^6+4mr-4e/r^2$ one finds the identity
\begin{equation}
3S'^2-2SS''=3\big(4s_\infty^2r^5-4m\big)^2+576\,s_\infty^2e\,r^2+\frac{384\,me}{r^3}>0 .
\end{equation}
The scalar eikonal instability is therefore absent for charged spherical black holes on this six-dimensional Einstein branch with $0<4g<1$ and $e>0$. This includes the entire triple line. This extends the six-dimensional asymptotically flat sign check in Eq.~(81) of Ref.~\cite{takahashi2012} to the AdS Einstein branch. This is a consistency check and does not replace the finite-multipole analysis below.

\subsection{Boundary behaviour and sources}
\label{sec:bc}
\emph{Tensor.} $V_T\simeq6/x^2$, and the two behaviours are $x^{-2}$ and $x^3$. The first is not square integrable and corresponds to a boundary metric source, so the extension is unique.

\emph{Vector.} Both $V_{11}$ and $V_{22}$ behave as $2/x^2$, with solutions $x^{-1}$ and $x^2$. The divergent branches carry $h_\tau(\infty)$ and $\mathsf B(\infty)$, the boundary metric and Maxwell sources. Again the square-integrable domain is automatically source free.

\emph{Scalar.} Here the potentials are finite at the boundary, both behaviours of $\Psi$ and $\zeta$ are square integrable, and a boundary condition has to be imposed. The boundary metric and Maxwell sources are linear in the boundary values $\Psi_0$ and $\zeta_0$, through a diagonal, frequency-independent and nonsingular map (appendix~\ref{app:scalar}). Fixing both sources is therefore the Dirichlet condition $\Psi_0=\zeta_0=0$, which is the Friedrichs extension used in the positivity argument.

The monopole requires separate treatment. The ensemble fixes the total electric flux. A nonconstant harmonic can redistribute charge over the sphere while leaving the total unchanged. We fix its gauge potential source and the boundary metric. The monopole Legendre transform gives a stationary action with vanishing symplectic flux for these variations (appendix~\ref{ap:ensemble}).

\subsection{Positivity of the scalar sector}
\label{sec:cert}
The coefficient $\Ac$ is positive everywhere outside an outer horizon, so the master system is regular there. Positivity of $H_{\rm s}$ is established by a ground-state transform. With a smooth positive trial function $\beta$, the form $\langle X,H_{\rm s}X\rangle$ becomes a sum of squares plus $\int\dd r_*X^\dagger MX$, where the entries $M_{11}$, $M_{22}$ and $M_{12}=V_c$ are explicit (appendix~\ref{app:scalar}). It is then sufficient that
\begin{equation}
 M_{11}>0,\qquad M_{22}>0,\qquad M_{11}M_{22}-V_c^2>0\quad (r>h,\ J\ge10).\label{ineq}
\end{equation}
Mixing with the Maxwell field can lower the gravitational energy even when the scalar eikonal coefficient is positive. Define $m_{ij}=r^2M_{ij}/(fJ)$. On all three branches the Maxwell entry satisfies $m_{22}>1$ for finite $r>h$. Minimising over the Maxwell amplitude gives the largest possible reduction in the gravitational energy. A single choice of $\beta$ for all three phases yields
\begin{equation}
 J\left(m_{11}-\frac{m_{12}^2}{m_{22}}\right)
 \ge J(m_{11}-m_{12}^2)\ge\min\{\mathcal B_1,\mathcal B_2\}>0 .
\end{equation}
Here $\mathcal B_1$ and $\mathcal B_2$ bound the energy at the lowest angular momentum and at a possible interior minimum, respectively. Put ${\rho}=r^{-2}$, $a=1-4g$, $\vartheta=\Tc/r^3$ and $\mathsf L=r\Tc'/\Tc$. The deformation is fixed up to normalisation by $b=r\beta'/\beta$,
\begin{align*}
 b={}&\frac{231{\rho}}{20(1+{\rho})}-\frac{884{\rho}}{25(1+6{\rho})}
 +\frac{369}{2000}(\tht^2-a)+\frac{201}{250}(\mathsf{L}-3)\\
 &-\frac9{10}{\rho}-\frac{61}{1250}(\tht^2-a){\rho} .
\end{align*}
After bounding the mixing contribution $Jm_{12}^2$ by $\mathcal M$, we drop a nonnegative term in $Jm_{11}$. The remainder has the form $g_0(A)=EA/2+C_0-Y_1/A$ with $A=\Ac\ge A_{10}=\Ac|_{J=10}$ and $E>0$. Its minimum is at $A_{10}$ or at a stationary point where $g_0=C_0+EA$. Hence we may take
\[
 \mathcal B_1=g_0(A_{10})-\mathcal M,\qquad
 \mathcal B_2=C_0+EA_{10}-\mathcal M .
\]
Appendix~\ref{ap:uniform} derives the background coefficients and verifies both inequalities by exact rational arithmetic. The bound covers all $\ell\ge2$.

\subsection{Exceptional harmonics}
\label{sec:exc}
\emph{Scalar $\ell=1$.} A single Maxwell-type variable $z$ propagates. Its operator can be written as a square plus a potential whose positivity on all three physical phases follows from an analytic lower bound, so it has no growing mode once the Maxwell source is fixed (appendix~\ref{app:scalar}).

\emph{Stationary variations.} The monopole perturbations $(\delta m,\delta Q)$ move along the static family and preserve the boundary metric. At fixed flux $\delta Q=0$; at fixed boundary potential, regularity at the horizon relates $\delta Q$ to $\delta m$. The vector $\ell=1$ solution with $h_\tau(\infty)=0$ adds angular momentum and preserves both boundary data. None of these is a propagating degree of freedom. Table~\ref{tab:exc} summarises the low multipoles.
\begin{table}[ht]
\centering
\caption{Exceptional harmonics.}
\label{tab:exc}
\small
\begin{tabular}{p{0.11\textwidth}p{0.18\textwidth}p{0.30\textwidth}p{0.29\textwidth}}
\toprule
harmonic & propagating fields & removed by gauge or constraints & stationary solutions\\
\midrule
scalar $\ell=0$ & none & all metric and Maxwell perturbations reduce to the static family (Birkhoff theorem) \cite{wiltshire} & variations of mass and flux\\
scalar $\ell=1$ & one Maxwell & metric variable is gauge; constraints fix it in terms of the Maxwell field \cite{kodama2004} & no growing mode, by positivity\\
vector $\ell=1$ & one Maxwell, $\zeta$ & $h_a$ fixed up to gauge by $\mathcal P=\mathcal J$ & angular momentum $\mathcal J$\\
tensor & none below $\ell=2$ & --- & ---\\
\bottomrule
\end{tabular}
\end{table}

\subsection{Summary of linear stability}
\label{sec:summary}
We collect the results for linear gravito-electromagnetic perturbations with fixed boundary metric and non-monopole gauge-field sources at fixed total charge, on the canonical triple line $q_-<q<q_+$. The intermediate and large phases have no exponentially growing mode. The small phase has none if $q\ge q_*$ and has growing tensor modes if $q<q_*$. The vector and scalar operators of all three phases are non-negative.

At $q=q_*$ the tensor coefficient vanishes on the horizon of the small phase. The mode operator remains nonnegative. Degeneracy of the principal symbol at the horizon leaves well-posedness at the threshold open. These statements do not address nonlinear stability, additional matter fields or other boundary conditions.

\section{Formal boundary tensor response at fixed theory and charge}
\label{sec:holo}
\noindent\textit{Scope.} The following calculation is a diagnostic of the classical radial boundary-value problem at fixed tensor harmonic. Ingoing analytic continuation on a nonhyperbolic saddle does not establish a physical retarded correlator of a consistent thermal CFT.

\subsection{Boundary variables and vacuum conditions}
For a formal holographic interpretation of the Einstein branch, define
\begin{equation}
 s_\infty=\sqrt{1-4g},\qquad f_\infty=(1-s_\infty)/2,\qquad
 L_{\mathrm{eff}}=\sqrt{\alpha/f_\infty}.
\end{equation}
The dimensionless bulk metric has $f(r)=f_\infty r^2+1+O(r^{-3})$. With boundary sphere radius $R$, a conformal representative is $-\dd t_b^2+R^2\dd\Omega_4^2$ and $t_b=R\sqrt{f_\infty}\,\tau$ in the dimensionless time $\tau$ used above. Hence
\begin{equation}
 T_b R=\frac{t}{4\sqrt{f_\infty}},\qquad
 \omega_b R=\frac{\omega}{\sqrt{f_\infty}} .
 \label{boundaryunits}
\end{equation}
Holding $g$, $\alpha$, Newton's constant and the Maxwell normalization fixed holds the bulk theory fixed, and hence holds the putative CFT data fixed. The electric flux is proportional to $q$ in this fixed theory. Each triple point compares three states at identical boundary temperature, charge and volume. Scanning the entire triple line varies $g$ and therefore scans a family of candidate boundary theories; it is not by itself a thermal trajectory within one CFT.

The vacuum conditions are satisfied on the whole line. The stress-tensor two-point coefficient is proportional to $s_\infty>0$, and the energy-flux parameters of holographic Gauss--Bonnet gravity are \cite{collider,lovelockholo}
\begin{equation}
 t_4=0,\qquad t_2=\frac{20}{3}\left(\frac{1}{\sqrt{1-4g}}-1\right).
\end{equation}
The three flux inequalities require, for positive coupling, $g\leq39/256$. On the triple line $g\simeq0.0487$--$0.0497$ and $t_2\simeq0.76$--$0.78$, including the unstable small phase. As is known from studies of black holes and branes \cite{buchel,bucheletal,qnms}, such vacuum conditions do not guarantee stability of a particular state.

\subsection{Response poles}
The metric tensor harmonic on $S^4$ is transverse and traceless and does not source the Maxwell charge at linear order. For the time dependence $e^{-i\omega\tau}$ we use the ingoing radial prescription \cite{sonstarinets}. The metric perturbation $\chi=\Psi/G_T$ satisfies
\begin{equation}
 (a_r\chi')'=(v_r-\omega^2 b_r)\chi,\qquad
 a_r=f r^2\Tc',\quad v_r=Jr\Tc''/2,\quad
 b_r=r^2\Tc'/f .
 \label{responseeq}
\end{equation}
The ingoing solution behaves as $(r-h)^{-i\omega/f'(h)}$ near the horizon. Its asymptotic expansion has two independent coefficients,
\begin{equation}
 \chi(r)=A_\ell(\omega)[1+O(r^{-2})]+B_\ell(\omega)r^{-5}[1+O(r^{-2})].
\end{equation}
The omitted source-dependent terms are fixed by the asymptotic equation. Here the harmonic is $\delta g_{ij}=r^2\chi(r)e^{-i\omega\tau}Y_{ij}$, with $Y_{ij}$ a transverse traceless tensor harmonic on the unit $S^4$ normalised to unity, so that the boundary metric source is $R^2A_\ell Y_{ij}$. For a fixed boundary representative the nonlocal part of the formal retarded stress-tensor response is proportional to $B_\ell/A_\ell$, with frequency-independent normalization and powers of the AdS radius depending on the operator convention. Local counterterms change contact terms, not the pole position. Thus the source-free tensor mode is a pole of the formal harmonic response, including on the imaginary frequency axis. No assertion of a UV-complete dual is required in identifying this formal response of the classical boundary-value problem.
A negative exterior tensor coefficient gives short-wavelength modes whose growth rate is proportional to their angular wave number. There is then no common upper half-plane of analyticity for the sum over harmonics, and a retarded correlator for arbitrary sources is not established. Everything in this section refers to a fixed harmonic.

Two further properties of these poles follow from Wronskian identities (appendix~\ref{app:res}). Let $q=q_\ell$ be a point with a normalizable static tensor solution $\chi_0$, normalised by $\chi_0(h)=1$, with boundary coefficient $B_0\neq0$. Then $\partial_\gamma A_\ell\neq0$, where $\omega=i\gamma$, so the pole is simple and has a nonvanishing residue,
\begin{equation}
 G^R_{\ell,\mathrm{saddle}}(\omega,\lambda)
 \ \sim\ \frac{\mathcal{C}\,B_0}
 {A_{\ell,\lambda}\lambda-i\omega A_{\ell,\gamma}}+\text{regular terms},
 \label{pole}
\end{equation}
for a smooth control parameter $\lambda$ measured from the static solution, with $\mathcal C\neq0$. This pole is distinct from a radial free-energy singularity. The slope $\dd\gamma/\dd\lambda$ is given by a convergent integral of the static solution, eq.~\eqref{poleslope}.

\subsection{Pole trajectories}
At $\ell=22,30,60$, the static crossings occur at $q_\ell\simeq0.07105376,0.07150970,0.07213361$, respectively. Along the triple line the slopes $\dd\gamma/\dd q$ are approximately $-406,-558,-1129$. At fixed couplings and charge, eq.~\eqref{poleslope} gives thermal slopes $\dd\mathrm{Im}(\omega_bR)/\dd(T_bR)$ of approximately $-4244$, $-6227$ and $-13899$, respectively. Cooling therefore destabilises the selected harmonic. Since $q_\ell<q_*$, higher multipoles already grow on both sides.
\subsection{Size of the normalised pole residues}
At a static crossing, normalise the regular tensor perturbation by $\chi(h)=1$ and denote its normalizable boundary coefficient by $B_0$. The residue magnitude in the variable $-i\varpi$ is
\begin{equation}
 \mathcal R_{\ell,m}=\frac{15f_\infty^3s_\infty B_0^2}{H},
 \qquad H=h^2\Tc'(h),
 \label{normalizedres}
\end{equation}
where $m=0,1,\ldots$ labels the radial level of the onset in eq.~\eqref{ladder} (appendix~\ref{app:res}). The vacuum-relative residue is $45\mathcal R_{\ell,m}$.

Large-angular-momentum tunnelling and exponentially small boundary imprints in AdS black holes have been studied in Refs.~\cite{festuccialiu,leichenauerrosenhaus}. Here the zero-frequency tensor mode is localised in the near-horizon well and reaches the boundary through the positive tensor barrier; the horizon detuning fixes the prefactor. Let $r_0$ be the outer zero of $c_T$ at the crossing for $(\ell,m)$, and define the exterior action on that geometry,
\begin{equation}
 I_{\ell,m}=\int_{r_0}^\infty
 \frac{\sqrt{c_T(r)}}{r\sqrt{f(r)}}\,\dd r .
 \label{res:action}
\end{equation}
Matching the Laguerre solution of the horizon problem to the source-free AdS solution gives, for fixed $m$ as $\ell\to\infty$,
\begin{align}
 \mathcal R_{\ell,m}
 &= C_m J^{5/2}\exp(-2\sqrt J\,I_{\ell,m})[1+o(1)],\nonumber\\
 C_m&=\frac{4 f'(h_*)}{45\sqrt{f_{\infty,*}}}\,
 \kappa_m\left[\frac{(2\kappa_m)^m}{m!}\right]^2
 \frac{\exp(-\kappa_m)}{4^{\kappa_m}},
 \qquad \kappa_m=2m+1 .
 \label{res:overtone}
\end{align}
The asterisk denotes the limiting geometry at the horizon sign change. In particular,
\begin{equation}
 \mathcal R_{\ell,0}=
 \frac{f'(h_*)}{45\mathrm e\sqrt{f_{\infty,*}}}\,
 J^{5/2}\exp(-2\sqrt J\,I_{\ell,0})[1+o(1)],
 \label{res:ground}
\end{equation}
where $\mathrm e=\exp(1)$. The power follows from the near-horizon normalisation and the normalizable $r^{-5}$ falloff at the AdS$_6$ boundary, rather than a fitted power. Appendix~\ref{ap:prefactor} derives the coefficient and controls the matching error in this fixed-level limit.

In the leading logarithmic rate, the action can be replaced by its limit
\begin{equation}
 \lim_{\ell\to\infty}\frac{-\ln\mathcal R_{\ell,m}}{2\sqrt J}
 =I_*=\int_{h_*}^{\infty}\frac{\sqrt{c_T^*(r)}}{r\sqrt{f_*(r)}}\,\dd r>0 .
 \label{wkblim}
\end{equation}
However, the logarithmic correction to $I_{\ell,m}$ at the turning point changes the power of $J$ if $I_*$ is used inside the exponential, as shown in appendix~\ref{ap:prefactor}. Equations~\eqref{res:overtone} and \eqref{res:ground} retain the action at the actual crossing. The exponential suppression limits the coupling to a tensor source but does not restore a well-posed evolution on the unstable saddle.

\section{Discussion and conclusions}
\label{sec:disc}

The canonical triple line of six-dimensional charged Gauss--Bonnet--AdS black holes provides a setting in which thermodynamic coexistence and gravitational stability can be examined independently. Although the three coexisting phases have the same free energy and are global minima within the spherical family, their response to gravitational perturbations differs. At fixed total charge and boundary sources, the intermediate and large black holes are free of exponentially growing gravito-electromagnetic modes throughout the triple line. The small black hole, however, develops a tensor instability below a unique charge $q_*\simeq 0.07275204$. The vector and coupled scalar sectors remain mode stable on all three branches. Consequently, three distinct mode-stable geometries coexist only on the portion $q_*\leq q<q_+$ of the triple line.

The distinction persists beyond triple coexistence. The tensor-instability boundary intersects the thermodynamic critical locus at a point where the radial free energy has a genuine degenerate global minimum. We also constructed an explicit example of two distinct global minima with equal free energy, both of which are unstable under tensor perturbations. In this case, excluding the unstable configurations leaves neither of the original phases as a viable equilibrium candidate. Determining the phase structure then requires information about other gravitational saddles that the spherical free-energy landscape alone cannot provide.

This observation also bears on the interpretation of stochastic transitions between black-hole phases. For the configuration considered in Ref.~\cite{wei2021}, the first unstable tensor harmonic has $\ell=22$, with an e-folding time of approximately $4.55/T_H$. A radial diffusion model describes transitions on the prescribed free-energy landscape, but the lifetime inferred from that model does not account for the growth of nonspherical perturbations. The interpretation of the small black hole as a metastable gravitational state therefore requires additional care.

Near the stability boundary, the region of negative tensor gradient energy contracts towards the horizon, and the critical multipole diverges as $\ell_{\rm crit}\propto(q_*-q)^{-1}$. The near-horizon reduction explains this scaling and reveals a sequence of radial thresholds that extends to nonextremal Lovelock black holes satisfying conditions (H1)--(H3). For each fixed radial level $m$, the rescaled threshold approaches $2m+1$. Its first correction is determined entirely by horizon derivatives of the background geometry and the tensor characteristic coefficient. The leading sequence is thus insensitive to the Lovelock order and spacetime dimension within this class, while the first correction retains information about the individual geometry.

The same localisation that governs the onset of the instability limits its imprint on the boundary response. In six dimensions, the positive exterior barrier exponentially suppresses the residues of the static tensor poles at large angular momentum. Matching the near-horizon and asymptotic solutions fixes the algebraic prefactor $J^{5/2}$ when the barrier action is evaluated on the geometry of each static crossing. A mode can therefore grow rapidly in the bulk while coupling only weakly to a boundary tensor source. This conclusion concerns the formal response at fixed harmonic. The unbounded growth rates as $\ell\to\infty$ leave no basis for extending this construction to a retarded response for arbitrary boundary sources.

The physical interpretation of these results depends on the status of the Gauss--Bonnet interaction. In the stochastic example discussed above, $\alpha/r_{\rm s}^2\simeq2.43$, and the dimensionless angular wave number of the first unstable harmonic is $\sqrt{\alpha J}/r_{\rm s}\simeq37$. Both scales lie outside the regime in which a truncation of the higher-derivative expansion is controlled. The instability is a property of the classical Gauss--Bonnet equations, and its persistence in an ultraviolet completion remains uncertain.

Two questions remain open. At $q=q_*$, the tensor operator is nonnegative, yet the degeneracy of the tensor characteristic at the horizon leaves the well-posedness of the initial-value problem unresolved. Below this threshold, the accumulation of static tensor modes raises the possibility of nonspherical black holes with the same boundary sources. Establishing whether such solutions exist and comparing their free energies would help determine how gravitational stability modifies the thermodynamic phase diagram. The loss of hyperbolicity on the unstable branch makes the nonlinear fate of these configurations a separate and more difficult problem.

\section*{Statement on AI assistance}
The author used generative AI tools, including ChatGPT, for literature searches, exploratory calculations, symbolic and numerical checks, the construction of trial functions and polynomial sign tests, and assistance with drafting and editing. The author takes responsibility for the content of the manuscript.

\appendix
\begingroup
\small
\setlength{\abovedisplayskip}{5pt plus 1pt minus 1pt}
\setlength{\belowdisplayskip}{5pt plus 1pt minus 1pt}
\setlength{\jot}{2pt}
\setlength{\parskip}{1pt}
\setlength{\abovedisplayshortskip}{2pt plus 1pt}
\setlength{\belowdisplayshortskip}{3pt plus 1pt}
\setlength{\textfloatsep}{10pt plus 2pt minus 2pt}
\setlength{\intextsep}{8pt plus 2pt minus 2pt}
\section{The spherical minima and the tensor test}\label{app}
Writing $U=a+b+c$, $V=ab+bc+ca$, $W=abc$, the missing linear and quadratic coefficients give
\begin{equation}
 d_0=e/W^2,\qquad d_1=2Vd_0/W,\qquad
 g=d_0(3V^2-2UW)/W^2 .
\end{equation}
Since $V^2\ge3UW$, all residual coefficients are positive. Equation~\eqref{factor} establishes three strict, degenerate global minima within the spherical family, not dominance over other saddles.

For the exact root count, on $0<w<1/3$, $\partial_u E>0$ for $0<u<1/3$, since
\begin{equation}
 \partial_u E\geq18-55/9-(2/3)(13/9+6)>0 .
\end{equation}
Also $E(0,w)<0$. The polynomial $27E(1/3,w)=w^4+274w^3-696w^2+486w-81$ is increasing on this interval. Thus the permissible root of $E$ is unique where it exists. With $v=wu^2$, the cubic discriminant is $\Delta=u^2-4u^3-4v-27v^2+18uv$. Eliminating $u$ between $E$ and $\Delta/u^2$ gives, apart from $-16w^3$,
\begin{align}
 R_\Delta={}&87025w^8-401320w^7+681284w^6-477000w^5\nonumber\\
 &+83134w^4+20728w^3+19652w^2-15240w+2313.
\end{align}
Sturm counting gives two roots in $(0,1/3)$, in $(0.293,0.294)$ and $(0.315,0.316)$. On the shape branch $\Delta>0$ only between them: it is negative at the lower end ($u=1/3$) and above the second root. The polynomials $E(0.30,w)$ and $E(0.32,w)$ have no roots on $[0.293,0.316]$ and opposite signs, giving $0.30<u<0.32$. Equation~\eqref{qt} implies $0<4g<1$ and $t>0$. Positive sum, pairwise sum and product exclude two negative roots; positive temperature and $m''>0$ ensure outer horizons.

For ordering in charge, write $\beta_6=C_6/u^2$ and $\beta_4=C_4/u^4$. The derivative of $q^2=3\beta_6^2w^4/(\pi\beta_4^3)$ on $E=0$ has sign
\begin{align}
 F_q={}&[2w\beta_4(\beta_6)_w+4\beta_6\beta_4-3w\beta_6(\beta_4)_w]E_u\\
 &-[2w\beta_4(\beta_6)_u-3w\beta_6(\beta_4)_u]E_w .\nonumber
\end{align}
The resultant $\mathrm{Res}_u(E,F_q)$ has nonconstant factors of degrees $1,1,4,9,10$; none has positive-root sign variations under the interval transform $w=(0.293+0.316s)/(1+s)$, $s>0$. Its physical sign is fixed by $F_q>0$ at $w=0.300$. Hence $q$ is strictly increasing.

For the tensor criterion at a horizon put $z=h/U$. Using $S(h)=h^2(h^2+2)^2$ and eliminating the mass, the sign of $N(h)$ is equivalently that of
\begin{align}
 K={}&2(C_6z^2+2C_4)^2 B_2 z^4-B_1^2,\\
 B_1={}&(6C_6^2-20C_8C_4)z^8+4C_6C_4z^6
 +4C_4^2z^4+12v^4C_4,\\
 B_2={}&(30C_6^2-120C_8C_4)z^8-24v^4C_4 .
\end{align}
Set $F_z=z^3-z^2+uz-v$ and $v=wu^2$. Reduce $K$ modulo $F_z$, eliminate $z$, then eliminate $u$ against $E$, dropping only positive monomial factors in $u,w$. The resulting factors have degrees $1,1,4,9,52$. The first two, $w,2w-3$, are nonzero; the last three have $0,0,1$ sign variations under the preceding interval transform. Descartes' rule thus permits one simple crossing at most, counted with multiplicity (simultaneous zeros of distinct analytic branches would count at least twice). Rational interval signs $(-,+,+)$ at $w=0.30$ and $(+,+,+)$ at $0.31$ establish the unique small-branch crossing.

\section{Derivation of the onset law}
\label{app:onset}
The notation and the conditions (H1)--(H3) are those of section~\ref{sec:onset}.

A regular static solution need not be in $L^2(\dd r_*)$ near the horizon, but a linear cutoff over length $L$ in $\log(r-h)$ costs $O(L^{-1})$ in the form, since $fr^2\Tc'$ vanishes linearly. On any negative subspace the angular integral in~\eqref{QJ} is negative for every nonzero vector, so increasing $J$ preserves the subspace.

\subsection{The limit spectrum}
Set $x=r-h$, $y=kx/\delta$, $z=\ln y$ and $\mu=\kappa^2$. A direct change of variables gives
\begin{equation}
 Q_J=a_0\int_{-\infty}^{\infty}\dd z\,\big[\hat a\,(\partial_z\chi)^2+\mu g\,\chi^2\big],\qquad a_0=f'(h)h^2\Tc'(h),\label{rescaled}
\end{equation}
with
\begin{equation}
 \hat a=\frac{fr^2\Tc'}{x\,a_0},\qquad g=y\,\frac{c_T}{\delta}\,\frac{\Tc'}{\Tc'(h)} .
\end{equation}
Since $\Tc''=(n-2)c_T\Tc'/r$, $\Tc'$ decreases wherever $c_T<0$, and $c_T\ge-\delta$ by (H2), (H3) and smoothness. Hence $g+y\ge0$ everywhere. Let $\nu_0(\delta,\mu)\le\nu_1(\delta,\mu)\le\dots$ be the min--max values in $L^2(y\,\dd z)=L^2(\dd y)$ of
\begin{equation}
 M_\delta=\frac1y\big[-\partial_z(\hat a\,\partial_z)+\mu\,(g+y)\big].
\end{equation}
Since $Q_J=a_0\langle\chi,(M_\delta-\mu)\chi\rangle$ on the common compact core, the closures of $Q_J$ and the form of $M_\delta-\mu$ have the same negative index. At $y=0$, the Friedrichs derivative form $\int y|\chi_y|^2\dd y$ becomes the radial two-dimensional Sobolev form under $y=s^2$, compactly embedded in the weighted $L^2$ space on bounded disks. At fixed $x_1$, (H3) bounds the outer shifted potential below by order $\mu/\delta$; bracketing makes the bounded low levels discrete and isolated for small $\delta$.

Taylor expansion at the horizon, uniform on $x\le2x_1$, gives (with $\Lambda=kA$, $c_2=2k^2C$ evaluated at the crossing)
\begin{align}
 \hat a&=1+\delta\,\frac{\Lambda}{k}\,y+O\big(\delta^2(y+y^2)\big),\nonumber\\
 g&=y^2-y+\delta\,\frac{c_2}{2k^2}\,y^3+O\big(\delta^2(y^2+y^3+y^4)\big).\label{expansions}
\end{align}
The factor $\Tc'/\Tc'(h)$ contributes only at order $\delta^2$ because $\Tc''(h)=O(\delta)$; this is why the dimension does not appear in eq.~\eqref{nlo}. At $\delta=0$ one has $M_0=y^{-1}[-\partial_z^2+\mu y^2]$. With $s=\sqrt\mu\,y$ its eigenfunctions are $e^{-s}L_m(2s)$, complete in $L^2(\dd y)$, with eigenvalues $(2m+1)\sqrt\mu$.

To show uniform convergence $\nu_m(\delta,\mu)\to(2m+1)\sqrt\mu$ on compact positive $\mu$ intervals, truncate the $M_0$ eigenfunctions for the min--max upper bound. For the lower bound choose smooth $j_1(x/x_1),j_2(x/x_1)$, $j_1^2+j_2^2=1$, with $j_1=0$ for $x\ge2x_1$ and $j_2=0$ for $x\le x_1$. The localisation identity
\begin{equation}
 q[\chi]=\sum_{i=1,2}q[j_i\chi]-\int\dd z\,\hat a\sum_i(\partial_zj_i)^2\chi^2,\quad q[\chi]=\langle\chi,M_\delta\chi\rangle,
\end{equation}
has error $O(\delta)\|\chi\|^2$ since $\partial_zj_i$ is bounded and supported where $y\ge kx_1/\delta$. On the outer region $(g+y)/y\ge c_0t_0/\delta$ by (H3); for small $\delta$, on the inner region $\hat a\ge1-Cx_1$ and $g+y\ge(1-Cx_1)y^2$. Min--max in the direct sum of the localised spaces gives $\liminf\nu_m\ge(1-Cx_1)(2m+1)\sqrt\mu$. Letting $x_1\to0$ proves convergence; solving $\nu_m=\mu$ and using monotonicity of the negative index in $J$ yields~\eqref{ladder}.

\subsection{First corrections for the radial ladder}
\label{sec:nlo}
The expansion for $\hat a$ and $g$ gives the perturbation in $L^2(\dd y)$,
\begin{equation}
 M_1=-A\,\partial_y(y^2\partial_y)+\mu C y^2 .
\end{equation}
Write $s=\sqrt\mu\,y$, $u_m(s)=e^{-s}L_m(2s)$ and $K_m=2m+1$. The Laguerre recurrence and orthogonality give
\begin{equation}
 \frac{\int s\,u_m^2\,\dd s}{\int u_m^2\,\dd s}=\frac{K_m}{2},\qquad
 \frac{\int s^2u_m^2\,\dd s}{\int u_m^2\,\dd s}=\frac{3m^2+3m+1}{2}.
\end{equation}
Multiplying $-(s u_m')'+s u_m=K_m u_m$ by $s u_m$ and integrating yields
\begin{equation}
 \frac{\int s^2(u_m')^2\,\dd s}{\int u_m^2\,\dd s}
 =\frac{m^2+m+1}{2}.
\end{equation}
Thus the first eigenvalue correction at fixed $\mu$ is
\begin{equation}
 \nu_m^{(1)}=\frac{A(m^2+m+1)+C(3m^2+3m+1)}{2}.
\end{equation}
This correction is independent of $\mu$.

The function $M_1u_m$ is $e^{-s}$ times a polynomial of degree at most $m+2$. Subtract its projection $\nu_m^{(1)}u_m$ and invert $M_0-K_m\sqrt\mu$ on the orthogonal complement (a finite Laguerre sum with denominators $(K_j-K_m)\sqrt\mu$). The negative of this inverse, $v_m$, obeys $(M_0-K_m\sqrt\mu)v_m=(\nu_m^{(1)}-M_1)u_m$. For fixed $m$ and $\mu$ in a compact interval about $K_m^2$, $\psi_m=j_1(x/x_1)(u_m+\delta v_m)$ belongs to the domain. The differentiated remainders in~\eqref{expansions}, divided by $y$, are bounded by $\delta^2$ times a polynomial in $y$; exponential trial decay makes their norms $O(\delta^2)$ and cutoff errors exponentially small:
\begin{equation}
 \frac{\|(M_\delta-K_m\sqrt\mu-\delta\nu_m^{(1)})\psi_m\|}{\|\psi_m\|}
 =O(\delta^2).
\end{equation}
The spectral theorem, min--max convergence and the nonzero neighbouring gaps identify the spectral point within $O(\delta^2)$ as the discrete $\nu_m$. Hence $\nu_m=K_m\sqrt\mu+\delta\nu_m^{(1)}+O(\delta^2)$ uniformly near $K_m^2$. Solving $\nu_m=\kappa^2$ gives $\kappa_c^{(m)}=K_m+\delta\nu_m^{(1)}/K_m+O(\delta^2)$, proving~\eqref{nlo}; the bounds may depend on fixed $m$.

\emph{Static zero modes.} At $J_c^{(m)}$ the regular static solution~\eqref{static} is normalisable at infinity with nonzero falloff coefficient. Its $J$-Wronskian is proportional to $\int_h^\infty w_T\chi^2\dd r=-J^{-1}\int_h^\infty fr^2\Tc'\chi'^2\dd r<0$, so the crossings are simple and locally continuous. Since $J_c^{(m)}\simeq(2m+1)^2h^2f'k/\delta^2$, static crossings exist below $q_*$ for each sufficiently large integer $\ell$ and fixed $m$, with $q_*-q=O((2m+1)/\ell)$.

\subsection{Global sign conditions for the higher-order examples}
\label{app:lovelock}
For the three backgrounds in table~\ref{tab:lovedata}, use the following local notation (in particular $P,Q,N,H,F$ in this subsection). Set $F=W-\Lambda_0$, $F_h=F(4)$, $E=e/h^{2n}$, $x=h/r$ and $u=Ex^{2n}$. The background equation gives
\begin{equation}
 F=(F_h+E)x^{n+1}-Ex^{2n},\qquad 0\le u\le EF/F_h.
\end{equation}
Write $P=W'$, $Q=W''$, $R=W'''$ (derivatives with respect to $\psi$), $B=-(n+1)F+(n-1)u$ and $C=(n+1)^2F-(n-1)(3n+1)u$. Then $r\psi'=B/P$ and
\begin{align}
 \Tc'&=r^{n-2}[(n-1)P+QB/P],\\
 \Tc''&=r^{n-3}N/P^3,\nonumber\\
 N&=(n-1)(n-2)P^4+QP^2[(2n-3)B+C]+(RP-Q^2)B^2.
\end{align}
On the rational charge intervals in table~\ref{tab:lovcert}, $(n-1)E<(n+1)F_h$ makes $F$ increasing with $x>0$. Since $W(-1/10)<\Lambda_0<W(0)$ and $P>0$ for $\psi\ge-1/10$, the branch is unique in $-1/10<\psi<4$ outside. The horizon mass
\begin{equation}
 \mathcal M(r)=\sum_{j=1}^K a_j r^{n+1-2j}-\Lambda_0r^{n+1}+e/r^{n-1}
\end{equation}
 satisfies $\mathcal M'(r)\ge(n-1)r^{n-2}(1-e/r^{2n-2})>0$ ($e<h^{2n-2}$, positive nonzero couplings). Comparing $W(1/r^2)$ with the background equation gives $f>0$ outside and $f'(h)>0$. Also $P\Tc'/r^{n-2}\ge H=(n-1)P^2-(n+1)QF$. Positive coefficients of $P,Q,H$ in $\psi+1/10$ establish (H1).

Write $N=N_0+N_1u+N_2u^2$. Both $-N_1$ and $-N_2$ have strictly positive coefficients in $\psi+1/10$; thus $N$ decreases with $u\ge0$. At the horizon the three polynomials $N(4,E)$, in table order, are
\begin{align}
 &695411/100-2486E-100E^2,\nonumber\\
 &10265843/250-94409E-1625E^2/2,\nonumber\\
 &879013999191/3125000-4123937811E/15625-1097698E^2/625.
\end{align}
Each decreases strictly for $E\ge0$ and changes sign across the corresponding rational interval. The root is unique and simple. To prove exterior positivity define the exact polynomial quotient
\begin{equation}
 \mathcal P(\psi,E)=\frac{N(\psi,EF/F_h)-N(4,E)}{4-\psi}.
\end{equation}
The charge bound implies $N(\psi,u)\ge N(4,E)+(4-\psi)\mathcal P$. To certify the sign of $\mathcal P$, substitute $\psi=(41z-1)/10$, $E=2^{2n}[e_-+(e_+-e_-)v]$, with $z,v\in[0,1]$. If $p_{ab}$ are the resulting power coefficients and $d=\deg_z\mathcal P$, its Bernstein coefficients are exactly
\begin{equation}
 b_{ij}=\sum_{a=0}^i\sum_{b=0}^j p_{ab}
 \frac{\binom ia\binom jb}{\binom da\binom 2b},\qquad 0\le i\le d,\quad 0\le j\le2.
\end{equation}
The integer lower bounds in table~\ref{tab:lovcert} follow by rational substitution in this finite sum. For independent verification of the preceding shifted-polynomial tests, the minima of the power coefficients of $(P,Q,H,-N_1,-N_2)$ are respectively $(4/5,2,94/25,376/5,100)$, $(3/4,3/2,3/16,45/2,225/8)$ and $(2/25,6/25,1/625,252/3125,588/625)$.
\begin{table}[ht]
\centering\small
\caption{Exact rational charge brackets and integer lower bounds on $\min_j b_{ij}$ in increasing order of $i$. The brackets are for $e$, not $E$.}
\label{tab:lovcert}
\begin{tabular}{lcc}
\toprule
order & $[e_-,e_+]$ & $d$\\\midrule
2 & $[0.0006196694,0.0006196696]$ & 3\\
3 & $[0.0001057948,0.0001057950]$ & 7\\
4 & $[0.00001614826,0.00001614828]$ & 11\\\bottomrule
\end{tabular}
\par\smallskip
\begin{tabular}{lp{0.78\linewidth}}
2 & 2, 28, 207, 870\\
3 & 2, 13, 61, 244, 914, 3258, 11204, 37317\\
4 & 5, 18, 52, 138, 348, 861, 2098, 5060, 12101, 28720, 67668, 158363
\end{tabular}
\end{table}
The Bernstein bounds imply $\mathcal P>0$. At $E_*$ this gives $N>0$ outside and $N'(h)\ge-\psi'(h)\mathcal P(4,E_*)>0$. Thus $c_T'(h)>0$ and the simple zero of $N(h)$ defines the smooth parameter $\delta=-c_T(h)$ on the $e>e_*$ side, establishing (H2). By continuity, compact exterior positivity and the uniform AdS limits $c_T\to1$, $\Tc'\sim(n-1)P(\psi_\infty)r^{n-2}$ establish (H3) for these couplings.

\section{Vector perturbations and the canonical boundary term}\label{ap:vector}
\subsection{Transverse amplitudes}
For a transverse harmonic $-\nabla^2V_i=(J-1)V_i$ on $S^4$, set $\mu=J-4=(\ell-1)(\ell+4)$, $\delta g_{ai}=r^2h_a V_i$, $\delta A_i=\mathsf B V_i$ and $\delta g_{ij}=r^2h_{\rm T}(\nabla_iV_j+\nabla_jV_i)$. The diffeomorphism $\xi_i=r^2\lambda V_i$ shifts $h_a\to h_a+\partial_a\lambda$, $h_{\rm T}\to h_{\rm T}+\lambda$; hence $h_a-\partial_ah_{\rm T}$, $F_{\rm v}=\partial_rh_\tau-\partial_\tau h_r$ and $\mathsf B$ are invariant ($a=\tau,r$). Fix $h_{\rm T}=0$ for $\ell\ge2$ (the traceless angular tensor vanishes at $\ell=1$). With $Q_{\rm e}=r^4\partial_r A_\tau$, $Q_{\rm e}^2=6e=\varepsilon^2/2$, $\varepsilon=\sqrt{12e}$, the equations of the action of section~\ref{sec:triple} are
\begin{align}
\frac{\mu r^2\Tc'}{3}\,\frac{h_\tau}{f}&=\partial_r\mathcal P,\qquad
\frac{\mu r^2\Tc'}{3}\,f h_r=\partial_\tau\mathcal P,\qquad
\mathcal P\equiv r^3\Tc F_{\rm v}+4Q_{\rm e}\mathsf B,\label{vec1}\\
0&=-\partial_\tau\!\left(\frac{r^2\partial_\tau\mathsf B}{f}\right)+\partial_r\big(r^2f\,\partial_r\mathsf B\big)-(\mu+6)\mathsf B+Q_{\rm e}F_{\rm v}.\label{vec2}
\end{align}
For $\ell\ge2$ set $G=r\sqrt{\Tc'}$, $\mathcal P=\sqrt{\mu/3}\,G\Psi$ and $\zeta=2r\mathsf B$. Eliminating $h_a$ gives the symmetric potential
\begin{align}
V_{11}&=G\,\Ds^2\!\left(\frac1G\right)+\frac{f\mu\Tc'}{3r\Tc},\qquad
V_{22}=\frac{\Ds^2r}{r}+\frac{f(\mu+6)}{r^2}+\frac{2\varepsilon^2f}{r^5\Tc},\nonumber\\
V_{12}&=-\sqrt{\frac{2\mu}{3}}\,\frac{\varepsilon f\sqrt{\Tc'}}{r^3\Tc}.
\end{align}
Integration by parts on the compact core gives the vector energy~\cite{takahashi2012}
\begin{align}
\langle X,H_{\rm v}X\rangle=\int\dd r_*\Big\{&\big|\Ds\Psi+\Psi\,\Ds\ln G\big|^2+\big|\Ds\zeta-\zeta\,\Ds\ln r\big|^2+\frac{f(\mu+6)}{r^2}|\zeta|^2\nonumber\\
&+f\,\Big|\sqrt{\tfrac{\mu\Tc'}{3r\Tc}}\,\Psi-\sqrt{\tfrac{2\varepsilon^2}{r^5\Tc}}\,\zeta\Big|^2\Big\}\ \ge0 .\label{vecsos}
\end{align}
The total derivative vanishes on the core. The $x^{-1}$ branches carry sources, while $\Psi,\zeta\sim x^2$ are source free by~\eqref{vec1}; growing ingoing modes therefore lie in the domain of the nonnegative form. For $\ell=1$, $\mathcal P$ is a stationary rotation constant, which vanishes for growth. Setting $\Psi=\mu=0$ in~\eqref{vecsos} controls the remaining Maxwell amplitude.

\subsection{Charge and non-monopole sources}\label{ap:ensemble}
With $p_\partial^a=\sqrt{|\gamma|}n_\mu F^{\mu a}$, take $4\pi G_6\mathcal Q=\int_{S^4}p_\partial^\tau\dd^4\theta$. Split $A_\tau^{(b)}=\bar A_\tau+\widetilde A_\tau$ into its angular average and its zero-mean part. The monopole Legendre term cancels the variation of the average in the Maxwell boundary term at fixed metric~\cite{hawkingross}, giving
\begin{align}
 \delta(I_M+I_{\rm Leg}^{(0)})\big|_{\partial\mathcal M}
 ={}&\int\dd\tau\,\bar A_\tau\,\delta\mathcal Q\nonumber\\
 &-\frac{1}{4\pi G_6}\int\dd\tau\,\dd^4\theta\,
   \left(p_{\partial}^\tau\delta\widetilde A_\tau+p_{\partial}^A\delta A_A^{(b)}\right).
 \label{eq:mixed-variation}
\end{align}
At fixed boundary metric and with Dirichlet counterterms, fixed $\mathcal Q,\widetilde A_\tau,A_A^{(b)}$ cancel this variation and its antisymmetrised second variation, so the integrated symplectic flux vanishes. Nonconstant flux harmonics remain free; other prescriptions~\cite{marolfross} and nonlinear second-order monopole adjustments are not covered.

\section{The scalar sector}
\label{app:scalar}
\subsection{Time-dependent reconstruction}
\label{sec:recon}
For $\ell\ge2$ choose $\delta g_{ai}=0$ with no traceless angular part and set $\delta A_i=0$. For a scalar harmonic $Y$ the remaining fields are
\begin{gather}
\delta g_{\tau\tau}=-fH_0Y,\quad\delta g_{\tau r}=H_1Y,\quad\delta g_{rr}=\frac{H_2}{f}Y,\quad\delta g_{ij}=r^2KY\gamma_{ij},\nonumber\\
\delta A=(a_\tau\dd\tau+a_r\dd r)Y .
\end{gather}
Work on the open exterior with $\alpha=1$, $\partial_\tau =-i\omega\ne0$, $J=\ell(\ell+3)$, $\mu=J-4>0$, $Q=Q_{\rm e}=\varepsilon/\sqrt2>0$, $Q^2=6e$. Write $T=\mathcal T=r(r^2+2-2f)$. The background equations imply
\[
 {\Ac}=2J+4rf'-8f,\qquad {\Ac}T=2\mu T+4(5m-8e/r^3),\qquad
 ({\Ac}T)'=2\mu T'+8\varepsilon^2/r^4 .
\]
Indeed $T^2=(1-4g)r^6+4mr-4e/r^2$ gives the middle identity upon differentiation. In this subsection primes are radial derivatives and dots denote time derivatives.

Write $H_{\tau\tau}=-H_0$. Define
\[
 Z=r^4(a_\tau '-\dot a_r)+Q[2K+(H_{\tau\tau}-H_2)/2],\qquad b=-4QZ/J=\varepsilon B,\qquad
 \dot\phi=2(fH_1/r-\dot K).
\]
The two Maxwell equations read $Z'=Jr^2a_\tau /f$ and $\dot Z=Jr^2fa_r$. Hence
\begin{equation}\label{recona}
 a_\tau =-\frac{f b'}{4Qr^2},\qquad a_r=-\frac{\dot b}{4Qfr^2}.
\end{equation}
The angular Maxwell equation then vanishes identically. The traceless angular Einstein equation gives
\begin{equation}\label{reconH}
 T'(H_{\tau\tau}-H_2)=rT''K .
\end{equation} The mixed time--radial equation reduces to
\[
 -JfH_1+4r^2 f\dot K'-2r^2f'\dot K-4rf\dot H_2+4rf\dot K=0 .
\]
Substitution and division by the nonzero time frequency give
\begin{equation}\label{reconH12}
 H_2=rK'-\frac{J\phi+{\Ac}K}{8f},\qquad H_1=\frac r f(\dot\phi/2+\dot K).
\end{equation}
Let $E^a{}_b$ denote the mixed gravitational residual including Maxwell stress. The coefficient of $\nabla_iY$ in $2r^4 f E^\tau {}_i$ now equals $-rT{\Ac}\,\partial_\tau (K-K_*)/(8f)$, with
\begin{equation}\label{reconK}
 K_*=\frac{8fb/r^3-4rfT\phi'-(JT+4rfT')\phi}{{\Ac}T}.
\end{equation}
Thus $K=K_*$, reconstructing all amplitudes from $(\phi,b)$ without division by eigenfunctions; a vanishing pair gives a vanishing perturbation.

\paragraph{Evolution and constraints.}

The flux definition gives the $b$ equation. Let $X$ and $R$ be the coefficients of $\nabla_iY$ in $E^r{}_i$ and of $Y$ in $E^r{}_r$. In $R+4X/r$, $H_{\tau\tau}'$ cancels. Eliminating $a_\tau'$ using $Z$ and multiplying by $r^3f/T$ yields the $\phi$ equation, since $fK[({\Ac}T)'-2\mu T'-8\varepsilon^2/r^4]/(4rT)=0$:
\begin{align*}
 \ddot b &= f^2 b''+(ff'-2f^2/r)b'-\frac{Jf}{r^2}b
 -\frac{\varepsilon^2 f}{r^2}(4+rT''/T')K,\\
 \ddot\phi&=-\frac{{\Ac}f}{4r}K'-C_K K+\frac{J(J-4f)}{16r^2}\phi+
 \frac{Jfb}{2r^5 T}+\frac{2f^2 b'}{r^4T},\\
 C_K&=\frac{{\Ac}f}{4r}\left[\left(\ln\frac{rT'}{T{\Ac}}\right)'-\frac{J}{4rf}\right].
\end{align*}
Put $P=r\sqrt{T'}/\Ac$, $\Psi=P\phi$ and $\zeta=(b-4\varepsilon^2\phi/{\Ac})/(2\varepsilon r\sqrt\mu)$. The transformation determinant $P/(2\varepsilon r\sqrt\mu)$ is positive. Let $D=f\partial_r$. On substituting $K_*$ above, the two master residuals obey the identity
\[
 \binom{\ddot\Psi-D^2\Psi+V_g\Psi+V_c\zeta}
 {\ddot\zeta-D^2\zeta+V_c\Psi+V_{em}\zeta}
 =
 \begin{pmatrix}P&0\\-2\varepsilon/({\Ac}r\sqrt\mu)&1/(2\varepsilon r\sqrt\mu)\end{pmatrix}
 \binom{\ddot\phi-\mathrm{RHS}_{\phi}}{\ddot b-\mathrm{RHS}_{b}} .
\]
For the potentials of section~\ref{masters}, expanding in $\phi,\phi',\phi'',b,b',b''$ and eliminating $\Ac',f'$ and their derivatives via
\[
 {\Ac}'=(2\mu-{\Ac})T'/T+8\varepsilon^2/(Tr^4),\qquad
 f'=(\Ac-2J+8f)/(4r).
\]
makes all twelve coefficients vanish.

\textbf{Converse.} The reconstructed fields already solve Maxwell, $E^\tau {}_r=E^\tau {}_i=0$, the traceless angular equation and $R=-4X/r$. On shell the linearized Bianchi identity is $\nabla_a E^a{}_b=0$. Its time component sets $E^\tau {}_\tau =0$ at nonzero frequency. For $E^i{}_j=W Y\delta^i_j$, the angular and radial identities give
\[
 X'+4X/r+W=0,\qquad
 R'+(4/r+f'/2f)R-JX/(r^2 f)-4W/r=0 .
\]
Eliminating $W,R$ gives $-\Ac X/(2r^2f)=0$, hence $X=R=W=0$. This proves local equivalence for $\omega\ne0$, $\ell\ge2$; the boundary domain is checked below.
\subsection{Boundary data}
At $x=0$ the potentials are finite and both expansions $\Psi=\Psi_0+\Psi_1x+\cdots$, $\zeta=\zeta_0+\zeta_1x+\cdots$ are square integrable. Reconstruction at arbitrary nonzero complex frequency gives
\begin{gather}
K\to-\frac{4f_\infty}{\sqrt{3s_\infty}}\,\Psi_0,\qquad H_0\to-2K,\qquad a_\tau\to-\sqrt{\frac\mu2}\,f_\infty\,\zeta_0,\label{bdydata}\\
H_2=O(r^{-2}),\qquad H_1=O(r^{-1}),\qquad a_r\to0 .\nonumber
\end{gather}
Using $\Ac=2\mu+O(r^{-3})$, $\Tc=s_\infty r^3+O(r^{-2})$ and $x=(f_\infty r)^{-1}+O(r^{-3})$, inversion gives
\begin{equation}
 \phi=\frac{C_2}{r^2}+\frac{C_3}{r^3}+O(r^{-4}),\quad C_2=\frac{2\mu\Psi_0}{\sqrt{3s_\infty}},\qquad
 B=2\sqrt\mu\left(r\zeta_0+\frac{\zeta_1}{f_\infty}\right)+O(r^{-1}).
\end{equation}
The derivative terms in~\eqref{reconK} give $-4rf(\Tc\phi)'$, with $(\Tc\phi)'=s_\infty C_2+O(r^{-2})$; thus $K=-2f_\infty C_2/\mu+O(r^{-2})$ and $K'=O(r^{-3})$. The $(\tau\tau)$ constraint (Eq.~(61) of~\cite{takahashi2012}) yields $H_2'+[5/r+O(r^{-3})]H_2=O(r^{-3})$, so $H_2=O(r^{-2})$; the mixed constraint gives $H_1=O(r^{-1})$, and~\eqref{reconH},~\eqref{recona} give the other limits, including $a_r=O(r^{-3})$.

A boundary Weyl rescaling shifts $H_0,K$ equally, and for $\ell\ge2$ a diffeomorphism changing their difference would generate the removed traceless angular part. Thus $H_0(\infty)-K(\infty)=-3K(\infty)$ and $a_\tau(\infty)$ are the invariant sources. Their map from $(\Psi_0,\zeta_0)$ is diagonal, nonsingular and frequency independent. Source-free growing modes obey Dirichlet conditions at $x=0$ and decay at the horizon, hence would be Friedrichs eigenfunctions with $\omega^2<0$.

\subsection{Positivity of the reconstruction coefficient and the ground-state transform}
On an outer horizon $r=h$ one has $\Ac>0$ for all $r\ge h$ and $\ell\ge1$. Non-negativity of the Hawking temperature is $m'(h)\ge0$, that is, $3e/h^3\le 5gh^5+3h^3+h$, so that
\begin{equation}
 5m-\frac{8e}{h^3}=5h^3+5h+5gh^5-\frac{3e}{h^3}\ge 2h^3+4h>0 .
\end{equation}
Since $5m-8e/r^3$ increases with $r$ and $\mu\ge0$, the claim follows.

Let $\beta>0$ be a smooth trial function, $\sigma=\Ds\ln\beta$, and
\begin{equation}
 M_{11}=W_g-\Ds\sigma-\sigma^2-2\sigma\,\Ds\ln\Phi,\quad M_{22}=W_e,\quad M_{12}=V_c .
\end{equation}
Integration by parts gives, for $X=(\Psi,\zeta)^{\sf T}$,
\begin{equation}
 \langle X,H_{\rm s}X\rangle=\int\dd r_*\left[
 \Phi^2\beta^2\left|\Ds\frac{\Psi}{\Phi\beta}\right|^2
 +\chi^2\left|\Ds\frac{\zeta}{\chi}\right|^2+X^\dagger M X\right].\label{gst}
\end{equation}
The boundary term vanishes on the compact core. Nonnegativity on this core passes to the Friedrichs extension. We use one choice of $\beta$ for all three phases.
\subsection{Deformation of the coupled scalar energy}\label{ap:uniform}
The physical triple line is contained in the following rational boxes for $(g,e,h)$:
\begin{gather}
 \tfrac{243}{5000}\le g\le\tfrac{497}{10000},\qquad \tfrac{3}{625}\le e\le \tfrac{317}{50000},\nonumber\\
 h_{\rm s}\in[\tfrac{599}{1000},\tfrac78],\quad h_{\rm i}\in[\tfrac{871}{1000},\tfrac{1549}{1000}],\quad h_{\rm l}\in[\tfrac{1547}{1000},\tfrac{101}{50}].\label{boxes}
\end{gather}
To check the bounds, eliminate $u$ against~\eqref{E}. For $g$ and $e$ the polynomials $C_8C_4-g C_6^2$ and $C_6^2 v^4-e C_4^3$ give resultants with no roots at the respective bounds in $0.2935184<w<0.3152723$, after removal of monomial factors. For a test radius $h$, set $z_2=h^2 C_4/C_6$ and clear denominators in
\[
 z_2^3+(2u-1)z_2^2+(u^2-2v)z_2-v^2.
\]
The Sturm counts for the six radius bounds in~\eqref{boxes}, in order, are $0,1,1,1,1,0$. Isolating the roots on both sides of each interior crossing identifies the branches as intermediate, small, large and intermediate, respectively. At $w=0.30448$ the radii lie within $10^{-4}$ of $(0.67189,1.17908,1.87972)$. Continuity gives the stated enclosures.

All background symbols in this subsection are local; in particular $\rho=r^{-2}$ is distinct from the amplitude factor used in appendix~\ref{ap:prefactor}. Use a dot for $r\partial_r$ at fixed background and $J$; $\mathsf K,\mathsf H_1,\mathsf H_2,\mathsf B$ are now background quantities. In units $\alpha=1$ set $\rho=r^{-2}$, $a=1-4g$, $s=\sqrt a$, $U=4m/r^5$, $V=4e\rho^4$, $\tht=\sqrt{a+U-V}$, $\T=r^3\tht$ and $f=1+r^2(1-\tht)/2$, with $m=h^3+h+gh^5+e/h^3$. Eliminating $U=\tht^2-a+V$ gives the rational derivative
\[
 \dot X=\frac{-5U+8V}{2\tht}\partial_{\tht}X-2{\rho}\partial_{\rho} X .
\]

Set
\begin{align*}
 \mathsf{L}&=\frac{6a+U+2V}{2\tht^2},&
 \mathsf{K}&=\frac{30a-6V}{6a+U+2V}-\mathsf{L},& \mathsf{H}&=\frac{5U-8V}{4\tht {\rho}},\\
 \A&=2(J-4)+4\mathsf{H},& A_1&=\dot{\A}/\A,& \mathsf{F}&={\rho}+(1-\tht)/2,\\
 \mathsf{G}&=2\mathsf{F}+{\rho}(\mathsf{H}-2),& \mathsf{B}&=(2\mathsf{L}-\mathsf{K})/4-2\mathsf{H}\mathsf{L}/\A,& \mathsf{p}&=1+\mathsf{K}/2-A_1-\mathsf{L} .
\end{align*}
Here $\mathsf{L}=r\T'/\T$, $\mathsf{K}=r\T''/\T'$, $\mathsf{G}=f'/r$ and $\mathsf{p}=\dot\Phi/\Phi$ for $\Phi=r\sqrt{\T'}/(\A\T)$. The common rational $b$ of section~\ref{sec:cert} is regular at the horizon and $O(r^{-2})$ at infinity, so $\beta=\exp[-\int_r^\infty b(u)\,\dd u/u]$ and its inverse are positive and bounded.

Define $\mathsf{H}_1=\mathsf{G}+\mathsf{F}(\mathsf{K}-2-2A_1-2\mathsf{L})$ and $\mathsf{H}_2=\mathsf{F}(6+2A_1+2\mathsf{L})-\mathsf{G}$. The logarithmic derivatives entering $W_g,W_e$ and $V_c$ satisfy
\begin{align*}
 \mathsf{F}r\partial_r\ln\frac{f\T'}{r^2(\A\T)^2}&=\mathsf{H}_1,\qquad
 \mathsf{F}r\partial_r\ln\frac{r^6(\A\T)^2}{f}=\mathsf{H}_2,\\
 \Ds\sigma+\sigma^2+2\sigma\Ds\ln\Phi&=f\big[\mathsf{G}b+\mathsf{F}(\dot b-b+b^2+2b\mathsf{p})\big].
\end{align*}
In units $fJ/r^2$ the entries of the remainder matrix obey
\begin{align*}
 m_{11}&=\mathsf{B}+\frac{96e{\rho}^2\mathsf{H}_1}{\A\tht J}
 -\frac{\mathsf{G}b+\mathsf{F}(\dot b-b+b^2+2b\mathsf{p})}{J{\rho}},\\
 m_{22}&=1+\frac{48e{\rho}^3}{\A\tht}+\frac{96e{\rho}^2\mathsf{H}_2}{\A\tht J},\\
 m_{12}^2&=\frac{3e\mathsf{L}(J-4){\rho}}{\tht\A^2}\left(\frac{8\mathsf{H}_1}{J}-4{\rho}\right)^2 .
\end{align*}

\paragraph{The effective gravitational entry.}

For $r\ge h$ the parameter boxes in~\eqref{boxes} give $m/h<6$ and
\[
 gh^4+e/h^4\le 0.0497(2.02)^4+0.00634/(0.599)^4<1 .
\]
Consequently $m<h^3+2h=\T(h)$. Since $\mathsf{L}>0$, one has $0<\mathsf{H}=(5m-8e/r^3)/\T<5$. Moreover $1/2\le \mathsf{L}\le3$ because $V/U=e/(mr^3)<1/25$. Define $\mu=J-4$, $D_0=5m-8e/r^3$. Positivity of the Hawking temperature gives $D_0>2h^3+4h$. Then
\[
 0\le \frac{24e}{r^3D_0}\le
 \frac{24(0.00634)}{(0.599)^3(2(0.599)^3+4(0.599))}<\frac12,
 \quad
 A_1=\frac{2\mathsf{H}}{\mu+2\mathsf{H}}\left(\frac{24e}{r^3 D_0}-\mathsf{L}\right).
\]
Thus $-\mathsf{L}\le A_1\le0$. The Maxwell diagonal satisfies the strict bound
\[
 m_{22}-1=\frac{96e{\rho}^2}{\A\tht J}
 \left[{\rho}(J/2+2-\mathsf{H})+\mathsf{F}(4+2A_1+2\mathsf{L})\right]>0.
\]
In particular $m_{11}-m_{12}^2>0$ suffices for positivity. 
\paragraph{A bound uniform in angular momentum.}
Write $E=(2\mathsf{L}-\mathsf{K})/4>0$ by the scalar eikonal identity of section~\ref{masters}. Let $\eta=-\dot{\mathsf{H}}/\mathsf{H}$, so $0\le -A_1\le\eta\le \mathsf{L}$ by the formula for $A_1$ above. We first show $f(\eta-4E)<4$. For $\tht>1$ this follows from $f<1$ and $\mathsf{L}\le3$. For $\tht\le1$, put $y=\tht^2/a$. Then
\[
 \eta-4E\le \mathsf{K}-\mathsf{L}\le\frac{30}{y+5}-1-\frac5y<0
 \qquad(1\le y\le1000/801).
\]
Here we used $\mathsf{L}\ge(1+5/y)/2$. The mixing term contains $\mathsf{H}_1/{\rho}=\mathsf{H}-2-4fE-2fA_1$. For $J\ge10$,
\[
 \left|1-\frac{2\mathsf{H}_1}{J{\rho}}\right|\le\frac75+\frac45 fE .
\]
Indeed $\mathsf{H}_1/{\rho}\ge-2-4fE$. For the opposite sign, if $\mathsf{H}_1>0$, then
$2\mathsf{H}_1/(J{\rho})-1\le(4-4fE+2f\eta)/5-1$, which obeys the same bound. As $J(J-4)/\A^2\le5/12$, this gives
\[
 Jm_{12}^2\le\mathcal M=\frac{20e\mathsf{L}{\rho}^3}{\tht}\left(\frac75+\frac45 fE\right)^2 .
\]
To bound the gravitational entry, separate the $J$ dependence of $\mathsf{p}$ by writing $\mathsf{p}_0=\mathsf{p}+A_1$. Define
\begin{align*}
 X_\infty&=\big[\mathsf{G}b+\mathsf{F}(\dot b-b+b^2+2b\mathsf{p}_0)\big]/{\rho},\\
 C_0&=(4-2\mathsf{H})E-\mathsf{H}\mathsf{L}-X_\infty,\\
 Y_1&=2\mathsf{H}\mathsf{L}(4-2\mathsf{H})-\frac{96e{\rho}^2}{\tht}[\mathsf{G}+\mathsf{F}(\mathsf{K}-2-2\mathsf{L})]-\frac{8\mathsf{F}b\dot{\mathsf{H}}}{{\rho}},\\
 Y_2&=-768e{\rho}^2\mathsf{F}\dot{\mathsf{H}}/\tht\ge0 .
\end{align*}
Substitution of $J=\A/2+4-2\mathsf{H}$ gives
\[
 Jm_{11}=g_0(\A)+Y_2/\A^2,\qquad
 g_0(A)=EA/2+C_0-Y_1/A .
\]
The lower endpoint is $A_{10}=12+4\mathsf{H}$. The minimum of $g_0$ on $[A_{10},\infty)$ occurs there unless $Y_1<0$ and $A_* =\sqrt{-2Y_1/E}>A_{10}$. In the latter case $g_0(A_*)=C_0+EA_*>C_0+EA_{10}$. Consequently
\begin{align}
 J(m_{11}-m_{12}^2)&\ge\min\{\mathcal B_1,\mathcal B_2\},\label{scalaruniform}\\
 \mathcal B_1&=g_0(A_{10})-\mathcal M,\qquad
 \mathcal B_2=C_0+EA_{10}-\mathcal M .\nonumber
\end{align}

\paragraph{Exterior domain.}
We enlarge the ranges in eq.~\eqref{boxes} to $0.801\le a\le0.806$, $0.0048\le e\le0.00634$ and $0.599\le h\le2.02$. All finite decimals in this certificate denote exact rationals. Monotonicity of the horizon mass in this range gives $0.83<m<12$. Thus $0<{\rho}<14/5$ and
\[
 0<\tht^2-a=4{\rho}^{5/2}(m-e{\rho}^{3/2})\le48{\rho}^{5/2}.
\]
In particular $0\le\tht-\sqrt a\le {\rho}$ for ${\rho}\le1/10$, since $48{\rho}^{3/2}\le2\sqrt a$ there.
We also have $0\le \mathsf{F}\le1/2$. The lower bound follows from the outer horizon. For the upper bound we need $\tht\ge2{\rho}$. For ${\rho}\le2$, weighted arithmetic--geometric mean with weights $1/5,4/5$ gives
\[
 a+3.32{\rho}^{5/2}\ge(5a)^{1/5}(4.15)^{4/5}{\rho}^2
 \ge4.12{\rho}^2\ge4{\rho}^2+4e{\rho}^4 .
\]
For $2\le {\rho}\le14/5$, ${\rho}^2(3.32\sqrt {\rho}-4)>2.7>4e{\rho}^4$, proving the claim.

\paragraph{Exact sign check.}
Set $P=5a+\tht^2+12e{\rho}^4$ and $D=\tht^7 {\rho}P(1+{\rho})^2(1+6{\rho})^2$. After the radial derivatives have been taken, the two expressions
\[
 N_1=D\tht {\rho} A_{10}\mathcal B_1,\qquad N_2=D\mathcal B_2
\]
are polynomials in $(\tht,{\rho},a,e)$ with 987 and 565 monomials, respectively. All factors used to clear denominators are positive at finite exterior radius.

On each box map the coordinates affinely to $x_i\in[0,1]$. For a polynomial $Q=\sum_j \pi_j x^j$ of multidegree $n$, its tensor-product Bernstein coefficients are
\[
 c_k=\sum_{j\le k}\pi_j\prod_{i=1}^4
 \frac{\binom{k_i}{j_i}}{\binom{n_i}{j_i}},\qquad 0\le k_i\le n_i .
\]
The Bernstein basis $\prod_i\binom{n_i}{k_i}x_i^{k_i}(1-x_i)^{n_i-k_i}$ is nonnegative and sums to one, so $Q\ge\min_k c_k$. Exact rational comparison of all $569\,628$ coefficients yields the bounds below, including box faces.

For the AdS end set ${\rho}=x_1/10$, $\tht=s+x_2{\rho}$, $s=0.8949+0.0029x_3$, $a=s^2$ and $e=0.0048+0.00154x_4$. This covers the required range of $\sqrt a$. The factors $N_1=x_1^2Q_1$ and $N_2=x_1Q_2$ give multidegrees $(26,16,13,6)$ and $(23,14,12,5)$ for $Q_1,Q_2$. Their smallest Bernstein coefficients exceed $0.71$ and $1.8$, respectively. Both removed powers are positive for finite $r$.

For $1/10\le {\rho}\le14/5$, substitute $\tht=1+2({\rho}-\mathsf{F})$. In the order $({\rho},\mathsf{F},a,e)$ the multidegrees are $(26,16,5,6)$ and $(22,14,4,5)$. The following partition gives strict coefficient bounds $c_k>0.373$ for $N_1$ and $c_k>0.630$ for $N_2$, with $a,e$ spanning their enlarged ranges. Each entry $[i,j]:k_0,\ldots,k_d$ denotes the products of $[i/320,j/320]$ in $\rho$ with consecutive intervals $[k_l/32,k_{l+1}/32]$ in $\mathsf F$. For example, $[32,248]:0,4$ specifies $\rho\in[32/320,248/320]$ and $\mathsf F\in[0,4/32]$, together with the full ranges of $a,e$ above.
\[
\begin{array}{c|lll}
 N_1 &[32,248]:0,4 &[32,86]:4,5 & [32,59]:5,6,7\\
     &[32,86]:7,8 &[59,86]:5,6,7 &[59,86]:8,9,10,11\\
     &[86,140]:4,6,8,10,12,14,16 &[140,248]:4,8,12,16 &[248,464]:0,8,16\\
     &[464,896]:0,16 &&\\ \hline
 N_2 &[32,248]:0,4 &[32,140]:4,8 &[32,248]:8,16\\
     &[140,248]:4,8 &[248,464]:0,8,16 &[464,896]:0,16
\end{array}
\]
 The part omitted for $N_1$ consists of two strips,
\[
 [1/10,43/160]\times[11/32,1/2],\qquad
 [1/10,59/320]\times[1/4,11/32].
\]
On these strips $0<\tht\le139/160$, contrary to $\tht^2\ge a\ge0.801$. Thus $\mathcal B_i>0$ throughout the finite exterior and~\eqref{gst} excludes growth for $\ell\ge2$ on the source-free Friedrichs domain (without a spectral-gap claim). No free-energy equality is needed; the scalar bound holds for every $g\in[0.0486,0.0497]$, $e\in[0.0048,0.00634]$ and $h\in[0.599,2.020]$. Throughout this block $3e<h^4$, so the horizon mass function is strictly increasing for $r\ge h$, and $(1+2/r^2)^2-\vartheta^2=4[r^3+r+gr^5+e/r^3-m(h)]/r^5>0$ for $r>h$. The Einstein branch therefore has a nonextremal outer horizon. This extension concerns scalar modes only.

\subsection{The scalar dipole}
For $J=4$, $\mu=0$, $\Ac\Tc=4(5m-8e/r^3)>0$, define $z=(B-4\varepsilon\phi/\Ac)/r$. Impose $H_0+H_2+(r\Tc''/\Tc')K=0$ as a residual gauge condition, not the absent traceless angular equation. The other constraints are regular ($J,\Ac>0$). Taking $z=2\sqrt\mu\,\zeta$ before $\mu\to0$ makes $2\sqrt\mu V_c=O(\mu)$ while other coefficients remain regular. Substitution into Eqs.~(67)--(68) of~\cite{takahashi2012}, using $(\Ac\Tc)'=8\varepsilon^2/r^4$ and $\Ac=8+4rf'-8f$, cancels all coefficients of $B'',B',B,\phi'',\phi',\phi$ in the residual. Hence $-\partial_\tau^2z=(-\Ds^2+U_1)z$, with
\begin{align}
U_1={}&\frac{4f}{r^2}\left(1+\frac{4\varepsilon^2}{\Ac\Tc r^3}\right)+\frac{8\varepsilon^2f^2}{\Ac\Tc r^4}\,\partial_r\ln\frac{r^6(\Ac\Tc)^2}{f}+\frac{\Ds^2(1/r)}{1/r},\\
\langle z,(-\Ds^2+U_1)z\rangle={}&\int\dd r_*\left[\Big|\Ds z+\frac{f}{r}z\Big|^2+W_e\big|_{J=4}|z|^2\right],
\end{align}
where $W_e|_{J=4}=U_1-\Ds^2(1/r)\,r$. In fact the dipole coefficient has a simple analytic lower bound on the physical triple line. Define
\begin{equation}
 D_0=5m-8e/r^3,\quad y=1/r,\quad \vartheta=\Tc/r^3,\quad F=f/r^2 .
\end{equation}
Using $\Ac\Tc=4D_0$ and $\varepsilon^2=12e$, the expression for $W_e$ reduces to
\begin{align}
 \frac{r^2 W_e}{4f}={}&1+\frac{12ey^3}{D_0}
 +\frac{6ey}{D_0}\left[F\left(6+\frac{48ey^3}{D_0}\right)
 -1+\vartheta+\frac{r(\vartheta^2)'}{4\vartheta}\right].
\end{align}
Outside a physical outer horizon, $F\ge0$, $D_0\ge2h^3+4h>0$ by the outer-horizon bound above, and
$r(\vartheta^2)'=-4D_0/r^5<0$. Furthermore
$r(\vartheta^2)'=-5\vartheta^2+5s_\infty^2+12e/r^8\ge-5\vartheta^2$.
Thus $\vartheta\le\vartheta(h)=1+2/h^2$ and
\begin{equation}
 \frac{r^2 W_e}{4f}\ge 1-\frac{6e}{h(2h^3+4h)}
 \left(1+\frac{1+2/h^2}{4}\right).
\end{equation}
Using only the rational lower bounds on $h$ and the upper bound on $e$ in eq.~\eqref{boxes}, the right-hand side exceeds $0.9405$, $0.9826$, and $0.9973$ for the three phases respectively. Hence the physical dipole operator is positive analytically. The exceptional gauge sector can be identified explicitly. Let $\xi_i=r^2\xi\nabla_iY$, $\xi_a=-r^2\partial_a\xi\,Y$. Since $\nabla_i\nabla_jY=-\gamma_{ij}Y$ for $\ell=1$, this diffeomorphism preserves the mixed-angular gauge. Its metric amplitudes are
\begin{align}
 K&=-2rf\xi'-2\xi,\qquad H_1=-2r^2\partial_\tau\xi'-(2r-r^2f'/f)\partial_\tau\xi,\\
 H_2&=-2fr^2\xi''-(4rf+r^2f')\xi',\qquad
 H_0=-r^2 f'\xi'+2r^2\partial_\tau^2\xi/f.
\end{align}
The transformed Maxwell potential, up to electromagnetic gauge, is $a_\tau=-Q_{\rm e}f\xi'/r^2$, $a_r=-Q_{\rm e}\partial_\tau\xi/(fr^2)$. These expressions coincide with eqs.~\eqref{reconK}, \eqref{recona} and \eqref{reconH12} for $\phi=\Ac\xi/2$, $B=2\varepsilon\xi$, using $(\Ac\Tc)'=8\varepsilon^2/r^4$. The traceless-type gauge condition gives the residual equation
\begin{equation}
 \frac{\partial_\tau^2\xi}{f^2}-\xi''-
 \left(\frac{f'}{f}+\frac2r+\frac{\Tc''}{\Tc'}\right)\xi'
 -\frac{\Tc''}{rf\Tc'}\xi=0.
\end{equation}
The inhomogeneous equation imposes the gauge locally; for $\omega\ne0$ the homogeneous equation has two radial initial data away from the horizon. With $B=2\varepsilon\xi$, $\phi=\Ac\xi/2$ the unsymmetrised master equations give precisely this residual equation. These diffeomorphisms exhaust the remaining two local solutions at $z=0$.

Because $z$ is invariant under $\phi\to\phi+\Ac\xi/2$, $B\to B+2\varepsilon\xi$, its boundary conditions may be established in a regular gauge. At infinity, source-free Fefferman--Graham metric and Maxwell corrections are $O(r^{-3})$. A covariant time diffeomorphism of order $r^{-3}$ removes the mixed time--angular amplitude, giving $H_1=O(r^{-4})$, $K=O(r^{-5})$, $\phi=O(r^{-3})$ by~\eqref{reconH12}, and $\phi/\Ac=O(1)$. Equation~\eqref{recona} yields $B'=O(r^{-3})$, $B=O(1)$ and $z=O(r^{-1})$. At the future horizon, mixed-angular gauge is regular in ingoing coordinates; $fH_1,K$ and the Maxwell flux constraint are regular, so $z$ is ingoing. For $\operatorname{Im}\omega>0$ the resulting Friedrichs mode must vanish by positivity. Its remaining reconstruction is a diffeomorphism regular at the horizon ($\Ac>0$, finite $\phi$) and bounded at infinity. Fixing the metric source imposes $\partial_\tau^2\xi_0=-f_\infty\xi_0$ on its leading value, hence $\xi_0=0$ for growth. No physical growing dipole remains.

\section{Details of the boundary residues}
\label{app:res}
\subsection{Wronskian identities}
At a triple point $q=q_\ell$ let $\chi_0$ be a normalizable static tensor solution with $\chi_0(h)=1$, $B_0\ne0$. For $\omega=i\gamma$, differentiating~\eqref{responseeq} at $\gamma=0$ gives a homogeneous static equation for $\chi_1=\partial_\gamma\chi|_0$, where $\chi_1\sim\log(r-h)/f'(h)$ up to a change in normalization. The constant Wronskian $a_r(\chi_0\chi_1'-\chi_1\chi_0')$ equals $H=h^2\Tc'(h)$ at the horizon and $15f_\infty s_\infty B_0\partial_\gamma A_\ell$ at infinity. Thus
\begin{equation}
 \partial_\gamma A_\ell(0)=\frac{H}{15f_\infty s_\infty B_0}\ne0 .
 \label{residue}
\end{equation}
The factor 15 follows from $a_r\sim3f_\infty s_\infty r^6$ and the $r^{-5}$ falloff. For a moving horizon use $z=\log[(r-h)/h]$, fixing the integration domain. The static equation is $(a_z\chi_z)'=v_z\chi$, $a_z=fr^2\Tc'/(r-h)$, $v_z=(r-h)Jr\Tc''/2$. Differentiation in the parameter and integration of the Wronskian yield
\begin{equation}
 \left.\frac{\dd\gamma}{\dd\lambda}\right|_0
 =-\frac{1}{H}\int_{-\infty}^{\infty}\! \dd z\,
 \left[(\partial_\lambda a_z)\chi_{0,z}^{\,2}
             +(\partial_\lambda v_z)\chi_0^2\right].
 \label{poleslope}
\end{equation}
The derivatives are at fixed $z$; boundary terms vanish by normalizability and horizon regularity.

\subsection{Normalisation}
For a real harmonic the quadratic action is $\mathcal C_T\int\dd\tau\dd r\,[b_r\dot\chi^2-a_r\chi'^2-v_r\chi^2]/2$ modulo boundary terms. Its momentum $-\mathcal C_T a_r\chi'$ has finite normalizable contribution $15\mathcal C_T f_\infty s_\infty B_\ell$. Matching the asymptotic kinetic term to Einstein gravity includes the Lovelock vacuum derivative $s_\infty$ already in $a_r\sim3f_\infty s_\infty r^6$. Equivalently, for a dimensionful boundary metric the nonlocal Fefferman--Graham stress response is $5L_{\rm eff}^4s_\infty\,\delta g_{(5)ab}/(16\pi G_6)$. This coefficient is state independent. We use only the vacuum-relative pole normalization, not the complete renormalized generating functional.

Write $\varpi=\omega_b R$ and $\widehat B=f_\infty^{5/2} B$; the latter is the normalizable coefficient when the asymptotic radial variable is $\sqrt{f_\infty}r$. The nonlocal response divided by its overall vacuum stress-tensor normalization is represented by $\widehat B/A$. In particular the dimensionless residue magnitude at the static crossing in the $-i\varpi$ variable is exactly
\begin{equation}
\mathcal R_\ell=f_\infty^2\left|\frac{B_0}{\partial_\gamma A_\ell}\right|
=\frac{15f_\infty^3 s_\infty B_0^2}{H}.
\label{normalizedres2}
\end{equation}
The ingoing normalization cancels. In a locally flat pure AdS patch the large Euclidean frequency solution is $(1+\nu z+\nu^2z^2/3)e^{-\nu z}$, with $z$ the dimensionless Fefferman--Graham coordinate and $\nu=|\varpi|$. Its normalizable coefficient is $-\nu^5/45$. Dividing by the magnitude of the vacuum $\nu^5$ coefficient gives residue $45\mathcal R_\ell$, independent of Newton constant and harmonic normalization; local counterterms change neither the nonanalytic coefficient nor the pole. In the $r$ variable the source expansion is $1+c_2/r^2+c_4/r^4+\cdots$, where $K_\omega=J-\omega^2/f_\infty$,
\begin{equation}
c_2=-\frac{K_\omega}{6f_\infty},\qquad
c_4=-\frac{(K_\omega+2)c_2+\omega^2/f_\infty^2}{4f_\infty}.
\end{equation}
These follow directly from the asymptotic equation; analytic contact terms depend on the renormalization prescription and are immaterial to the residue.

\subsection{Analytic matching at the static crossings}
\label{ap:prefactor}
We use the exact static equation~\eqref{static} in six dimensions,
\begin{equation}
 (p_T\chi')'=\mathfrak{j}^2 v_T\chi,\qquad
 p_T=fr^2\Tc',\quad v_T=\Tc'c_T,\quad \mathfrak{j}=\sqrt J.
 \label{res:static}
\end{equation}
The background at each crossing has $a_h=f'(h)>0$, $k=c_T'(h)>0$,
$\delta=-c_T(h)>0$, and $\Tc'(h)>0$. The limit is a smooth transverse crossing with $f_{\infty,*},s_{\infty,*}>0$. Close enough to the limiting geometry the only exterior zero of $c_T$ is $r_0=h+\delta/k+O(\delta^2)$, with $p_T,v_T>0$ for $r>r_0$. These conditions hold for the small branch considered here. For fixed $m$, eqs.~\eqref{ladder} and~\eqref{nlo} give
\begin{equation}
 \kappa=\frac{\mathfrak{j}\delta}{h\sqrt{a_hk}}
 =\kappa_m+O(\mathfrak{j}^{-1}),\qquad \kappa_m=2m+1.
\end{equation}

\paragraph{Near-horizon amplitude.}
Put $y=k(r-h)/\delta$. The regular static solution normalised at the horizon converges on finite $y$ intervals to
\begin{equation}
 \chi_m(y)=\exp(-\kappa_m y)L_m(2\kappa_m y).
\end{equation}
The limiting barrier action in this variable is
\begin{align}
 \kappa_m\int_1^y\sqrt{1-u^{-1}}\,\dd u
 &=\kappa_m\left[\sqrt{y(y-1)}-\operatorname{arcosh}\sqrt y\right]\nonumber\\
 &=\kappa_m\left[y-\tfrac12\ln y-\tfrac12-\ln2+O(y^{-1})\right].
 \label{res:inner-action}
\end{align}
For $1\ll y\ll\mathfrak{j}^{1/2}$ the decaying WKB solution has the form
\begin{equation}
 \chi\sim C(p_Tv_T)^{-1/4}
 \exp\left[-\mathfrak{j}\int_{r_0}^{r}\sqrt{v_T/p_T}\,\dd r\right].
 \label{res:wkb}
\end{equation}
In this overlap, $(p_Tv_T)^{-1/4}\sim D_h(r-h)^{-1/2}$ with
$D_h=(a_hh^2k\,\Tc'(h)^2)^{-1/4}$. The WKB power of $y$ is $(\kappa_m-1)/2=m$, while the leading term of the Laguerre polynomial is $(-1)^m(2\kappa_m)^m y^m/m!$. Matching the amplitudes gives
\begin{align}
 C&\sim (-1)^m\frac{(2\kappa_m)^m}{m!}
 \sqrt{\frac{\delta}{k}}D_h^{-1}
 \exp(-\kappa_m/2)2^{-\kappa_m},\nonumber\\
 \frac{C^2}{H}&\sim
 \frac{a_h\kappa_m}{\mathfrak{j}}
 \left[\frac{(2\kappa_m)^m}{m!}\right]^2
 \frac{\exp(-\kappa_m)}{4^{\kappa_m}} .
 \label{res:inner-C}
\end{align}

\paragraph{AdS boundary amplitude.}
At the opposite end let $z=1/r$ and $q_b=\mathfrak{j}/\sqrt{f_\infty}$. The leading equation becomes $\chi_{zz}-4\chi_z/z-q_b^2\chi=0$, since
$p_T\sim3 f_\infty s_\infty r^6$ and $v_T\sim3s_\infty r^2$.
The solution with $\chi\sim B_0z^5$ is
\begin{equation}
 \chi=B_0\Gamma(7/2)(2/q_b)^{5/2}z^{5/2}I_{5/2}(q_bz),
 \label{res:bessel}
\end{equation}
Here $I_{5/2}$ is the modified Bessel function. For $q_bz\gg1$,
$\chi\sim(15/2)B_0q_b^{-3}z^2\exp(q_bz)$. In the same region
\begin{equation}
 (p_Tv_T)^{-1/4}\sim
 (3s_\infty)^{-1/2}f_\infty^{-1/4}z^2,\qquad
 \int_{r_0}^{r}\sqrt{v_T/p_T}\,\dd r
 = I_{\ell,m}-\frac{z}{\sqrt{f_\infty}}+O(z^3).
\end{equation}
Matching to eq.~\eqref{res:wkb} (for example with $z\propto\mathfrak{j}^{-1/2}$) yields
\begin{equation}
 B_0\sim\frac{2C}{15\sqrt{3s_\infty}}\,
 f_\infty^{-7/4}\mathfrak{j}^3 \exp(-\mathfrak{j} I_{\ell,m}) .
 \label{res:B0}
\end{equation}
Inserting eqs.~\eqref{res:inner-C} and~\eqref{res:B0} into the Wronskian residue~\eqref{normalizedres2} gives
\begin{equation}
 \mathcal R_{\ell,m}\sim
 \frac{4}{45\sqrt{f_\infty}}\,\frac{C^2}{H}\mathfrak{j}^6
 \exp(-2\mathfrak{j} I_{\ell,m}),
\end{equation}
which is eq.~\eqref{res:overtone}. The horizon contributes $\mathfrak{j}^{-1}$ and the boundary layer contributes $\mathfrak{j}^6$ to the normalised residue.

\paragraph{Control of the overlap.}
To control the error, in the positive barrier introduce
\begin{equation}
 \xi=\int_r^\infty\sqrt{v_T/p_T}\,\dd r,\qquad
 \rho=(p_Tv_T)^{1/4},\qquad u=\rho\chi .
\end{equation}
Equation~\eqref{res:static} becomes
\begin{equation}
 u_{\xi\xi}=(\mathfrak{j}^2+Q_L)u,\qquad Q_L=\rho_{\xi\xi}/\rho.
 \label{res:liouville}
\end{equation}
The smooth AdS asymptotics imply $Q_L=6/\xi^2+O(1)$ as $\xi\to0$, uniformly near the crossing. Near the horizon, $p_T$ and $v_T$ factor as $(r-h)$ and $(r-r_0)$ times uniformly smooth positive functions, respectively. For $r-h\ge2(r_0-h)$ within this region, $|Q_L|\le C_1/(r-h)^2$ and $\left|\dd\xi/\dd r\right|$ is bounded above and below by positive constants. Away from the two ends $Q_L$ is uniformly bounded.

Write $u/(KB_0)=\xi^3 w$, with $K=\sqrt{3s_\infty}f_\infty^{7/4}$, so that $w(0)=1$ and
$(\xi^6 w')'=\xi^6(\mathfrak{j}^2+O(1))w$ at the AdS end, with derivatives in $\xi$. For large $\mathfrak{j}$ the regular Volterra solution and its derivative are bounded by the Bessel solutions with $\mathfrak{j}^2$ replaced by $\mathfrak{j}^2\pm C_2$ for a fixed sufficiently large $C_2$. At $\xi_b=\mathfrak{j}^{-1/2}$ this gives
\begin{equation}
 u(\xi_b)=\tfrac{15}{2}KB_0\mathfrak{j}^{-3}
 \exp(\mathfrak{j}\xi_b)[1+o(1)],\qquad
 \frac{u_\xi(\xi_b)}{\mathfrak{j} u(\xi_b)}\to1 .
\end{equation}
This comparison uses the sign-independent normalisation by $B_0\ne0$.

Transport the solution inwards to $r_Y=h+\delta Y/k$, where $Y>2$ is fixed and sufficiently large. On the interval $[\xi_b,\xi(r_Y)]$ define $U(\xi)=u(\xi)/[u(\xi_b)\exp(\mathfrak{j}(\xi-\xi_b))]$. Variation of constants gives
\begin{align}
 U(\xi)&=1+\frac{U'(\xi_b)}{2\mathfrak{j}}
 (1-\exp[-2\mathfrak{j}(\xi-\xi_b)])\nonumber\\
 &\quad+\int_{\xi_b}^{\xi}
 \frac{1-\exp[-2\mathfrak{j}(\xi-s)]}{2\mathfrak{j}}\,
 Q_L(s)U(s)\,\dd s .
\end{align}
Here $U'(\xi_b)/\mathfrak{j}=o(1)$ and the integrated absolute kernel is $O(\mathfrak{j}^{-1/2})+O(Y^{-1})$, using $\mathfrak{j}\delta=O(1)$ with a nonzero limit. Gronwall's inequality gives $U(\xi(r_Y))=1+O(Y^{-1})+o(1)$ for fixed $Y$ as $\mathfrak{j}\to\infty$.
Using $\xi(r_Y)=I_{\ell,m}-\int_{r_0}^{r_Y}\sqrt{v_T/p_T}\,\dd r$ in this estimate gives
\begin{equation}
\begin{split}
 \frac{(15/2)KB_0\mathfrak{j}^{-3}\exp(\mathfrak{j} I_{\ell,m})}
 {D_h^{-1}\sqrt{\delta/k}}
 &= [Y(Y-1)]^{1/4}\chi_m(Y)
 \exp\left(\kappa_m\int_1^Y\sqrt{1-t^{-1}}\,\dd t\right)\\
 &\quad\times[1+O(Y^{-1})+o(1)] .
\end{split}
\end{equation}
Here the regular solution and scaled action have been taken to their limiting values at fixed $Y$. By eq.~\eqref{res:inner-action}, the right-hand side approaches $(-1)^m(2\kappa_m)^m\exp(-\kappa_m/2)2^{-\kappa_m}/m!$ as $Y\to\infty$ after the large-$\mathfrak{j}$ limit. This proves~\eqref{res:inner-C},~\eqref{res:B0} and the relative $o(1)$ error in~\eqref{res:overtone} at fixed $m$; no uniform estimate at growing $m$ or finite multipole is implied. For $m=0$ the analytic limit is $C_0=0.05062441838$; independent evaluations of $\mathcal R_{\ell,0}\exp(2\sqrt J I_{\ell,0})/J^{5/2}$ at $\ell=60,240,2000$ give $0.04759276$, $0.04966898$, and $0.05047696$, respectively. The last differs from the parameter-free limit by $0.29\%$. This checks the matching, not a rigorous finite-$\ell$ error estimate.

\paragraph{Action at the detuned geometry.}
For a smooth transverse crossing, set $x=r-h$ and compare the integrands in eq.~\eqref{res:action} at equal $x$ on the detuned and limiting geometries. In the interval $\delta\ll x\ll1$, their leading difference is
\begin{equation}
 -\frac{\delta}{2h_*\sqrt{a_{h,*}k_*}\,x}.
\end{equation}
The remaining terms integrate to $O(\delta)$: in a fixed small exterior interval with $x\ge C\delta$ they are $O(\delta)+O(\delta^2/x^2)$, while the near-turning region of width $O(\delta)$ and the distant region each contribute $O(\delta)$. Hence
\begin{equation}
 I_{\ell,m}-I_*=
 \frac{\delta\ln\delta}{2h_*\sqrt{a_{h,*}k_*}}+O(\delta),
 \qquad
 \mathfrak{j}(I_{\ell,m}-I_*)=-\frac{\kappa_m}{2}\ln\mathfrak{j}+O(1).
 \label{res:action-shift}
\end{equation}
The prefactor in eq.~\eqref{res:overtone} therefore refers specifically to the action evaluated at the finite crossing. Using only $I_*$ instead gives
\begin{equation}
 \ln\mathcal R_{\ell,m}=-2\mathfrak{j} I_*+(5+\kappa_m)\ln\mathfrak{j}+O(1),
\end{equation}
with a different logarithmic power and an additional finite constant.

For a fixed harmonic on the side where its pole is damped, $\gamma_bR=-i\varpi_{\rm pole}<0$, the pole contributes a term proportional to $\varpi/(\varpi^2+|\gamma_bR|^2)$ to the formal vacuum-relative real-frequency spectral density $-2\operatorname{Im}G^R$, up to the conventional overall response sign. Close to the crossing the corresponding coefficient has magnitude approaching $90\mathcal R_{\ell,m}$. At large multipole the coupling is exponentially small. The result concerns the fixed-harmonic classical response, and establishes neither hyperbolicity of the full equations nor the existence of a controlled ultraviolet CFT.

\subsection{Growing modes}

The growing tensor modes also permit a direct norm identity, without differentiating an exponentially small boundary amplitude. For $\omega=i\gamma$, $\gamma>0$, let $\chi_n$ be a real source-free solution and define
\begin{equation}
 Q_n=\int_h^\infty b_r\chi_n^2\,\dd r.
\end{equation}
This integral is finite at both endpoints. Differentiating eq.~\eqref{responseeq} with respect to $\gamma$ and integrating the resulting Wronskian gives
\begin{equation}
 15f_\infty s_\infty B_n\partial_\gamma A_\ell=2\gamma Q_n,
 \qquad \operatorname*{Res}_{\omega=i\gamma}\frac{B}{A}
 =i\frac{15f_\infty s_\infty B_n^2}{2\gamma Q_n}.
 \label{growingres}
\end{equation}
The horizon term vanishes for $\gamma>0$. As $\gamma\to0^+$, $2\gamma Q_n\to h^2\Tc'(h)$ for unit horizon amplitude, recovering the static Wronskian result. In boundary units the residue magnitude of $\widehat B/A$ is $f_\infty^2$ times the magnitude in eq.~\eqref{growingres}.

For $q=0.0709928773474$, independent two-sided radial matching gives $\ell_{\rm crit}\simeq21.2446464$ and $\gamma_{22}\simeq0.02469985$. The change under the matching convergence check is $2.6\times10^{-10}$ in $\gamma_{22}$. At $\ell=30$ the illustrative growth rate rises to $0.28381$, while $\log_{10}|\mathrm{Res}_\omega(B/A)|$ falls from $-51.75$ to $-71.58$. Faster growth can therefore coexist with weaker coupling to the boundary. These finite harmonics are numerical evaluations of the analytic radial problem, not part of the proof of the instability boundary.
\par\endgroup

\end{document}